\documentclass[twocolumn]{aastex701}
\usepackage{amsmath}
\graphicspath{{./figures/}}
\newcommand{\OIII}{[\ion{O}{3}]}
\newcommand{\ha}{\mbox{H$\alpha$}}
\newcommand{\hb}{\mbox{H$\beta$}}
\newcommand{\kms}{\ensuremath{\mathrm{km\,s^{-1}}}}
\shorttitle{A Protocluster Complex at $z=1.41$}
\shortauthors{Ma et al.}
\defcitealias{zhu_romanxyzI_2026}{Paper~I}
\begin{document}
\title{RomanXYZ IV. Witnessing the Assembly of a Protocluster Complex at Cosmic Noon with Roman Grism Spectroscopy}

\author[0009-0003-5402-4809]{Zheng Ma}
\affiliation{Steward Observatory, University of Arizona, 933 North Cherry Avenue, Tucson, AZ 85721, USA}
\email[show]{mazh@arizona.edu}

\author[0000-0003-3307-7525]{Yongda Zhu}
\affiliation{Steward Observatory, University of Arizona, 933 North Cherry Avenue, Tucson, AZ 85721, USA}
\email{yongdaz@arizona.edu}

\author[0000-0003-1344-9475]{Eiichi Egami}
\affiliation{Steward Observatory, University of Arizona, 933 North Cherry Avenue, Tucson, AZ 85721, USA}
\email{egami@arizona.edu}

\author[0000-0003-3310-0131]{Xiaohui Fan}
\affiliation{Steward Observatory, University of Arizona, 933 North Cherry Avenue, Tucson, AZ 85721, USA}
\email{xfan@arizona.edu}

\author[0000-0002-1574-2045]{Junyu Zhang}
\affiliation{Steward Observatory, University of Arizona, 933 North Cherry Avenue, Tucson, AZ 85721, USA}
\email{junyuzhang@arizona.edu}

\author[0000-0003-4651-8510]{Jiani Ding}
\affiliation{Steward Observatory, University of Arizona, 933 North Cherry Avenue, Tucson, AZ 85721, USA}
\email{jianiding@arizona.edu}

\author[0000-0002-5367-8021]{Minghao Yue}
\affiliation{Steward Observatory, University of Arizona, 933 North Cherry Avenue, Tucson, AZ 85721, USA}
\email{yuemh@arizona.edu}

\author[0000-0002-8651-9879]{Andrew J. Bunker}
\affiliation{Department of Physics, University of Oxford, Denys Wilkinson Building, Keble Road, Oxford, OX1 3RH, UK}
\email{andy.bunker@physics.ox.ac.uk}

\author[0009-0006-2158-9784]{Katherine Panebianco}
\affiliation{Steward Observatory, University of Arizona, 933 North Cherry Avenue, Tucson, AZ 85721, USA}
\email{kpanebianco@arizona.edu}

\author[0000-0001-6561-9443]{Yang Sun}
\affiliation{Steward Observatory, University of Arizona, 933 North Cherry Avenue, Tucson, AZ 85721, USA}
\email{sunyang@arizona.edu}

\author[0000-0001-9262-9997]{Christopher N. A. Willmer}
\affiliation{Steward Observatory, University of Arizona, 933 North Cherry Avenue, Tucson, AZ 85721, USA}
\email{cnaw@as.arizona.edu}

\author[0009-0003-7532-3197]{Arshia Akhtarkavan}
\affiliation{Steward Observatory, University of Arizona, 933 North Cherry Avenue, Tucson, AZ 85721, USA}
\email{aakhtarkavan@arizona.edu}

\author[0000-0003-2344-263X]{George D. Becker}
\affiliation{Department of Physics and Astronomy, University of California, Riverside, CA 92521, USA}
\email{george.becker@ucr.edu}

\author[0000-0002-6184-9097]{Jaclyn B. Champagne}
\affiliation{Space Telescope Science Institute, 3700 San Martin Drive, Baltimore, MD 21218, USA}
\email{jchampagne@stsci.edu}

\author[0000-0002-1894-3301]{Tim Eifler}
\affiliation{Steward Observatory, University of Arizona, 933 North Cherry Avenue, Tucson, AZ 85721, USA}
\email{timeifler@arizona.edu}

\author[0009-0008-1839-2969]{Fabian Hervas-Peters}
\affiliation{Steward Observatory, University of Arizona, 933 North Cherry Avenue, Tucson, AZ 85721, USA}
\email{fhervaspeters@arizona.edu}

\author[0000-0002-4982-0208]{Yu-Hsiu Huang}
\affiliation{Steward Observatory, University of Arizona, 933 North Cherry Avenue, Tucson, AZ 85721, USA}
\email{yhhuang@arizona.edu}

\author[0000-0001-7673-2257]{Zhiyuan Ji}
\affiliation{Steward Observatory, University of Arizona, 933 North Cherry Avenue, Tucson, AZ 85721, USA}
\email{zhiyuanji@arizona.edu}

\author[0000-0002-5768-738X]{Xiangyu Jin}
\affiliation{Department of Astronomy, University of Michigan, 1085 South University Avenue, Ann Arbor, MI 48109, USA}
\email{jxiangyu@umich.edu}

\author[0000-0001-8356-2014]{Elisabeth Krause}
\affiliation{Steward Observatory, University of Arizona, 933 North Cherry Avenue, Tucson, AZ 85721, USA}
\affiliation{Department of Physics, University of Arizona, 1118 East Fourth Street, Tucson, AZ 85721, USA}
\email{krausee@arizona.edu}

\author[0000-0001-5211-1958]{Laura C. Keating}
\affiliation{Institute for Astronomy, University of Edinburgh, Royal Observatory, Edinburgh, EH9 3HJ, UK}
\email{laura.keating@ed.ac.uk}

\author[0000-0002-2725-302X]{Yongming Liang}
\affiliation{National Astronomical Observatory of Japan, 2-21-1 Osawa, Mitaka, Tokyo 181-8588, Japan}
\affiliation{Institute for Cosmic Ray Research, The University of Tokyo, 5-1-5 Kashiwanoha, Kashiwa, Chiba 277-8582, Japan}
\email{yongming.liang@nao.ac.jp}

\author[0000-0001-6052-4234]{Xiaojing Lin}
\affiliation{Department of Astronomy, School of Science, Westlake University, Hangzhou, Zhejiang 310030, P. R. China}
\email{xiaojinglin.astro@gmail.com}

\author[0000-0003-4247-0169]{Yichen Liu}
\affiliation{Steward Observatory, University of Arizona, 933 North Cherry Avenue, Tucson, AZ 85721, USA}
\email{yichenliu@arizona.edu}

\author[0000-0002-6221-1829]{Jianwei Lyu}
\affiliation{School of Astronomy and Space Science, Nanjing University, Nanjing 210093, P. R. China}
\affiliation{Key Laboratory of Modern Astronomy and Astrophysics, Nanjing University, Ministry of Education, Nanjing 210093, P. R. China}
\email{jianwei@nju.edu.cn}

\author[0009-0002-7190-9775]{Emily Macbeth}
\affiliation{Steward Observatory, University of Arizona, 933 North Cherry Avenue, Tucson, AZ 85721, USA}
\email{macbeth@arizona.edu}

\author[0000-0002-9226-5350]{Sangeeta Malhotra}
\affiliation{Astrophysics Science Division, Goddard Space Flight Center, Greenbelt, MD 20771, USA}
\email{sangeeta.malhotra@nasa.gov}

\author[0000-0003-4924-5941]{Maria Pudoka}
\affiliation{Steward Observatory, University of Arizona, 933 North Cherry Avenue, Tucson, AZ 85721, USA}
\email{pudoka@arizona.edu}

\author[0000-0001-8630-2031]{D\'avid Pusk\'as}
\affiliation{Steward Observatory, University of Arizona, 933 North Cherry Avenue, Tucson, AZ 85721, USA}
\email{dpuskas@arizona.edu}

\author[0000-0002-1501-454X]{James E. Rhoads}
\affiliation{Astrophysics Science Division, Goddard Space Flight Center, Greenbelt, MD 20771, USA}
\email{james.e.rhoads@nasa.gov}

\author[0000-0002-5104-8245]{Pierluigi Rinaldi}
\affiliation{Department of Astronomy, The University of Texas at Austin, Austin, TX 78712, USA}
\affiliation{Cosmic Frontier Center, The University of Texas at Austin, Austin, TX 78712, USA}
\email{prinaldi@utexas.edu}

\author[0000-0002-4622-6617]{Fengwu Sun}
\affiliation{Department of Astronomy, School of Science, Westlake University, Hangzhou, Zhejiang 310030, P. R. China}
\email{sunfengwu@westlake.edu.cn}

\author[0000-0003-0747-1780]{Wei Leong Tee}
\affiliation{Department of Astronomy and Astrophysics, The Pennsylvania State University, 525 Davey Lab, University Park, PA 16802, USA}
\email{wmt5159@psu.edu}

\author[0000-0002-7633-431X]{Feige Wang}
\affiliation{Department of Astronomy, University of Michigan, 1085 South University Avenue, Ann Arbor, MI 48109, USA}
\email{fgwang@umich.edu}

\author[0000-0003-0871-8941]{Jiachuan Xu}
\affiliation{Department of Physics, Northeastern University, Boston, MA, 02115, USA}
\email{jiac.xu@northeastern.edu}

\author[0000-0001-5287-4242]{Jinyi Yang}
\affiliation{Department of Astronomy, University of Michigan, 1085 South University Avenue, Ann Arbor, MI 48109, USA}
\email{jyyangas@umich.edu}

\begin{abstract}
We report the discovery of a previously unrecognized dense concentration of emission-line galaxies at $z=1.41$ in the Euclid Deep Field North using Roman commissioning grism spectra. The core, OD1.4, contains 20 emission-line galaxies within a projected radius of 2~cMpc and lies within a larger structure containing 108 Roman members within 10~cMpc. Two neighboring density peaks coincide with the previously known concentration around the powerful radio galaxy 7C~1756+6520 and the quiescent galaxy candidates in EDF-N~8. These three peaks trace different galaxy populations within the complex, which also hosts seven spectroscopically confirmed active galactic nuclei, including four quasars. The broad-line AGN fraction among its Roman members is about four times the field value.
% Furthermore, the broader $1.40<z<1.44$ slice contains 14 DESI quasars where five are expected from the redshift distribution of DESI quasars around the field. 
Simulated structures with similar galaxy counts in the core typically grow into clusters with halo masses above $10^{14}\,M_\odot$ by $z=0$. By uncovering its core, Roman reveals how the previously known radio and quiescent concentrations fit into the larger structure of an assembling protocluster complex at cosmic noon. Future Roman surveys will provide a more comprehensive view of protocluster assembly across different environments.
\end{abstract}


\section{Introduction}\label{sec:intro}

Galaxy protoclusters are fundamental components of the large-scale structure of the Universe and the progenitors of present-day galaxy clusters \citep{chiang2013,overzier2016}. Recent observations with the James Webb Space Telescope (JWST) have revealed numerous galaxy overdensities and protoclusters at high redshifts ($z>5$), extending into the first billion years of cosmic history \citep[e.g.,][]{wang2023,helton2024,champagne2,fudamoto2026}. These structures provide valuable laboratories for investigating the role of environment in the formation and evolution of galaxies and their central supermassive black holes (SMBHs). Although environment is known to influence galaxy quenching, starburst activity, and active galactic nucleus (AGN) activity, the physical mechanisms driving their environmental dependence remain poorly understood.

In the local Universe, the central regions of galaxy clusters are dominated by red, quiescent galaxies, while the fraction of star-forming galaxies increases toward the cluster outskirts and the surrounding field \citep{dressler1980,gomez2003,wetzel2012}. The excess of quiescent galaxies in dense environments is commonly interpreted as a result of environmental quenching \citep{peng2010,nantais2017,vanderburg2020}. The old stellar populations of massive cluster galaxies suggest that they assembled much of their stellar mass at early cosmic epochs \citep{webb2020}. Substantial populations of quiescent galaxies have been identified in high-redshift (proto)clusters \citep{strazzullo2013,jin2024,sillassen2026}, and recent JWST observations suggest that accelerated galaxy evolution and suppressed star formation in overdense environments may already occur within the first billion years of cosmic history ($z$\,$>$\,5.5, \citealp{morishita2025,witten2026}).

High-redshift (proto)clusters can also be sites of enhanced
star formation activity \citep{tran2010,brodwin2013,hayashi2016,shimakawa2018},
with several systems hosting remarkable concentrations of
dusty starburst galaxies
\citep{casey2015,umehata2015,oteo2018,miller2018}. In some systems, the star formation–density relation reverses relative to that observed in the local Universe \citep[e.g.,][]{elbaz_reversal_2007,santos_reversal_2015}.
The simultaneous occurrence of numerous short-lived
starbursts within individual protoclusters raises the
possibility that starburst activity is triggered by
a common environmental mechanism \citep{casey2016}.
Recent JWST observations have further revealed environmental
variations in the star formation histories of galaxies
in overdensities at $z>6$ \citep{champagne1,witten2026}.
Enhanced gas accretion, galaxy interactions, and mergers
may contribute to the elevated star formation activity
in these environments, although their relative importance
remains uncertain.

Luminous AGN are less common in local clusters than in the field \citep[e.g.,][]{martini2009,martini2013}, whereas enhanced AGN fractions have been reported in several high-redshift (proto)clusters \citep{lehmer2009,digbynorth2010,casey2015,krishnan2017,tozzi2022}. Recent JWST observations have also identified accreting SMBHs, including the newly discovered population of little red dots (LRDs), residing in prominent galaxy overdensities during the epoch of reionization \citep{schindler2025,fudamoto2026}. However, statistical studies of JWST-selected AGN and LRDs have found no significant environmental dependence of their incidence \citep{lin2026,guia2026}. The relationship between AGN activity and galaxy environment therefore remains uncertain.

While galaxy quenching, starburst activity, and AGN activity have been extensively investigated through (proto)cluster--field comparisons, less is known about their spatial variations within individual large-scale structures. Protoclusters often comprise multiple overdensity peaks with distinct galaxy populations and potentially different assembly histories \citep{chiang2013,overzier2016,cucciati2018,jin2024,champagne1,witten2026}. Such systems provide valuable laboratories for investigating galaxy evolution in different environments within a single assembling structure. However, at intermediate redshifts ($1<z<2$), conventional cluster searches preferentially identify systems with established quiescent galaxy populations or detectable hot intracluster gas, potentially overlooking less evolved systems dominated by star-forming galaxies \citep{yamamoto2026}.

Wide-area rest-frame optical emission-line spectroscopy offers a new and complementary approach to identifying such systems and bridging the observational gap between high-redshift protoclusters and mature galaxy clusters. This is particularly important at cosmic noon ($z\sim1$--3), when cosmic star formation and SMBH accretion are near their peaks \citep{madau2014}. With its wide field of view and near-infrared slitless spectroscopy, the Nancy Grace Roman Space Telescope is particularly well suited to mapping large-scale structures and tracing star formation and AGN activity \citep{wang2022}. Combined with multiwavelength imaging that enables the identification of quiescent galaxies, Roman observations provide an opportunity to investigate the interplay between galaxy growth, quenching, and SMBH accretion within assembling clusters.

In this Letter, we report the discovery of an overdensity of emission-line galaxies at $z\sim1.4$ in the Euclid Deep Field North using Roman slitless spectroscopy. Together with a nearby overdensity of quiescent galaxies identified by \citet{mai2025}, the previously identified radio galaxy 7C 1756+6520, and multiple luminous AGN including DESI quasars, this system provides a valuable opportunity to investigate the spatial heterogeneity of galaxy evolution and SMBH activity within an assembling large-scale structure at cosmic noon.

Throughout this Letter, we adopt the Planck 2018 cosmology \citep{planck2018}, with
$H_0=67.66\,{\rm km\,s^{-1}\,Mpc^{-1}}$,
$\Omega_m=0.310$, and $\Omega_\Lambda=0.689$.
All magnitudes are given in the AB system.
We denote comoving and proper distances by cMpc
and pMpc (or pkpc), respectively.

\section{Data and Observations}
\subsection{Roman observations and data reduction}
\label{sec:roman}

We use imaging and G150 grism spectroscopy obtained with the
Wide Field Instrument (WFI) on the Nancy Grace Roman Space
Telescope during commissioning. The grism observations were
obtained between 2026 October 14 and 30 under programs 1012
and 1033, comprising 78 exposures with a total integration
time of 5.8\,hr. The effective survey area is
$1.09\,{\rm deg}^{2}$, with median grism exposure times
of 9.1 and 1.8\,ks in the central $0.42\,{\rm deg}^{2}$
and the surrounding $0.67\,{\rm deg}^{2}$, respectively.
The G150 grism covers $0.97$--$1.92\,\mu$m, with a
resolving power of $R\simeq460(\lambda/1\,\mu{\rm m})$
for point sources, encompassing \hb,
\OIII~$\lambda\lambda4959,5007$, and \ha\ at $z\simeq1.41$.
The accompanying imaging comprises seven filters, F062,
F087, F106, F129, F146, F158, and F184, with varying
spatial coverage and depth.

The data were processed using the RomanXYZ pipeline, and we use the RomanXYZ v1.0p catalogs for EDF-N. The data reduction, spectral extraction, and catalog construction are described in \citet[][hereafter \citetalias{zhu_romanxyzI_2026}]{zhu_romanxyzI_2026}. All source IDs in this Letter (e.g., 277802 or RomanXYZ-J269p65-277802) are those of the RomanXYZ v1.0p catalog, except where a DESI target ID is given.

\subsection{Grism redshifts}
\label{sec:redshifts}

For each source, we adopt the preferred grism redshift,
$z_{\rm best}$, derived by combining an emission-line
template fit with the photometric redshift and a
magnitude--size prior \citepalias{zhu_romanxyzI_2026}. We select sources
with $z_{\rm best}>0.3$ and either a grade A redshift (see \citetalias{zhu_romanxyzI_2026} for the grade definitions) or the \texttt{robust} flag set,
yielding a sample of 20,577 sources. The \texttt{robust} flag identifies
robust emission-line detections based on their significance,
spatial profiles, and consistency across individual exposures.
Since a robust line detection does not necessarily guarantee
a correct line identification, we also repeat the overdensity
search using only the 17,702 grade A sources.

We assess the reliability of our adopted redshift selection
by comparison with JWST/NIRSpec from NEXUS \citep{zhuang_nexus_2026} and Dark Energy Spectroscopic
Instrument (DESI) DR1 redshifts \citep{desiDR1} with a confidence flag of 2
in the RomanXYZ catalog. At $1.2<z_{\rm spec}<1.6$,
32 of 33 NIRSpec galaxies and 208 of 214 DESI galaxies
agree within $|\Delta z|/(1+z_{\rm spec})<0.005$,
corresponding to agreement fractions of 97.0\% and
97.2\%, respectively. The NIRSpec redshifts were used
to calibrate the grism redshift reliability, while DESI
provides an independent assessment \citepalias{zhu_romanxyzI_2026}.

\subsection{Ancillary data}\label{sec:ancillary}

We supplement the Roman grism redshifts with published
spectroscopy of the 7C\,1756+6520 field
\citep{galametz2010,casasola2018} and DESI Data Release~1
\citep{desiDR1}.

We also use ancillary optical and near-infrared photometry
provided by the RomanXYZ catalog, including Subaru Hyper
Suprime-Cam (HSC) $grizy$ photometry from the Hawaii
eROSITA Ecliptic Pole Survey (HEROES; \citealt{Taylor2023})
and Euclid $Y$, $J$, and $H$ photometry \citep{Euclid_Q1, Euclid_DR1}. We also include Spitzer/IRAC 3.6 and 4.5\,$\mu$m
photometry from the Cosmic Dawn Survey (DAWN) pre-launch catalog for the Euclid Deep Field North \citep{Zalesky2025}, adopting unique counterparts within $0\farcs5$ of the RomanXYZ positions.

For the photometric selection of member galaxies, we adopt the photometric redshifts from the RomanXYZ v1.0p catalog. The photometric redshift is adopted from the Euclid photometric redshift for sources with a counterpart within $0\farcs3$, and we use the RomanXYZ photometric redshift
otherwise \citepalias[Appendix~B.3]{zhu_romanxyzI_2026}.

% For the photometric selection, we adopt the Euclid
% photometric redshift where a counterpart is available
% within $0\farcs3$ and the RomanXYZ photometric redshift
% otherwise. We use the rest-frame colors provided by the
% RomanXYZ catalog, derived from fits to Roman, Legacy
% Surveys DR10, and Euclid photometry, excluding F146
% \citep{zhu_romanxyzI_2026}.

\section{Results}\label{sec:results}
\subsection{Identification of OD1.4}\label{sec:search}

We searched for galaxy overdensities among the 20,577 sources at $z_{\rm best}>0.3$ satisfying the selection criteria described in Section~\ref{sec:redshifts}. For each source, we counted the number of neighboring galaxies, $N_{\rm obs}$, within a projected radius of 2\,cMpc and a redshift interval of $|\Delta z|<0.005(1+z)$. At $z=1.41$, these criteria correspond to a projected radius of $1\farcm6$ (830\,pkpc) and a line-of-sight velocity offset of $|\Delta v|<1500$\,\kms, where $\Delta v=c\,\Delta z/(1+z)$.

We quantify the galaxy
overdensity as
\begin{equation}
    \delta_{\rm gal} =
    \frac{n_{\rm gal}}{\langle n_{\rm gal}\rangle}-1
    = \frac{N_{\rm obs}}{N_{\rm exp}}-1,
\end{equation}
where $n_{\rm gal}$ and $\langle n_{\rm gal}\rangle$
are the observed and mean galaxy number densities,
respectively, and $N_{\rm exp}$ is the expected number
of galaxies within the same volume.

To estimate $N_{\rm exp}$, we counted the number of
sources within the projected aperture irrespective
of redshift, $N_R$, and the number within the redshift
interval across the entire field, $N_z$, excluding the
central source in both cases. Assuming that redshift
is independent of sky position, the expected number
of neighbors is
\begin{equation}
    N_{\rm exp} = \frac{N_R N_z}{N-1},
\end{equation}
where $N$ is the total number of sources in the sample.
This approach accounts for spatial variations in the
projected source density, although the redshift
distribution may also vary with survey depth. Because $N_z$ is counted at the redshift of each source, $N_{\rm exp}$ also follows the decline in the number of detected galaxies with redshift for a given flux limit.

The largest excess of galaxies, $N_{\rm obs}-N_{\rm exp}$,
is found around RomanXYZ-J269p65-277802 at $z=1.411$,
with 19 neighbors compared to 2.12 expected, corresponding
to $\delta_{\rm gal}=7.98$. Restricting the search to
the 17,702 grade A sources, we recover the largest excess
around the same galaxy, with 17 neighbors compared to
1.87 expected ($\delta_{\rm gal}=8.08$). The persistence
of the overdensity under the more stringent redshift
selection supports the robustness of the detection. We name this overdensity RomanXYZ-J269-OD1.4, hereafter OD1.4. OD1.4 corresponds to the $z=1.410$ overdensity candidate identified by \citetalias{zhu_romanxyzI_2026}, one of the richest concentrations in the commissioning field.

\subsection{Core members}\label{sec:members}
Including the central galaxy, we identify 20 galaxies
within the 2\,cMpc detection aperture and $|\Delta v|<1500$\,\kms, which we mark as
the core members of OD1.4 (Table~\ref{tab:members}).
We adopt their mean sky position, R.A. $=269\fdg43413$,
decl. $=+65\fdg29814$, and median redshift,
$z=1.409$, as the center and systemic redshift of
OD1.4, respectively.

Of the 20 core members, 18 have grade A redshifts,
while the remaining two have grades B and C and satisfy the \texttt{robust} criterion. The redshifts of 12 members are determined primarily from \ha, seven from \OIII, and one from [\ion{N}{2}]~$\lambda6583$, in the AGN 285026, whose [\ion{N}{2}] is stronger than the blended \ha.

We combine the available HSC, Euclid, Roman, and IRAC
photometry to estimate stellar masses
and star formation rates (SFR) through spectral energy
distribution (SED) fitting with the \texttt{fast\_SED} module from PhotoIFU
\citep{Zhu_photoifu_2026}. Following the RomanXYZ photometric convention \citepalias{zhu_romanxyzI_2026}, we exclude the exceptionally broad F146
filter, which overlaps the F106, F129, F158, and F184 bands, from our fiducial fits. We use F146, the deepest Roman band, only for source detection and magnitude selection. We adopt the photometric catalog in \citetalias{zhu_romanxyzI_2026}, with the emulator retrained for the Roman filters (Y.~Zhu et al., in preparation). We require
at least five usable photometric bands and fix the
redshift to the adopted spectroscopic redshift where
available and otherwise to the photometric redshift. Table~\ref{tab:members} lists the inferred stellar masses and SFRs of the core members.

We measure a line-of-sight velocity dispersion of
$232\pm108$\,\kms\ using the biweight scale estimator
\citep{Beers1990}, with the uncertainty estimated through
jackknife resampling. Comparisons with DESI and NIRSpec redshifts give a scatter of approximately 270\,\kms\ for galaxies similar to the core members. Modeling the core velocities with this error distribution leaves the intrinsic dispersion unresolved, with an approximate 95\% upper limit of 300\,\kms.

\subsection{The surrounding structure}\label{sec:surroundings}

\begin{figure*}[!t]
\centering
\includegraphics[width=0.96\textwidth]{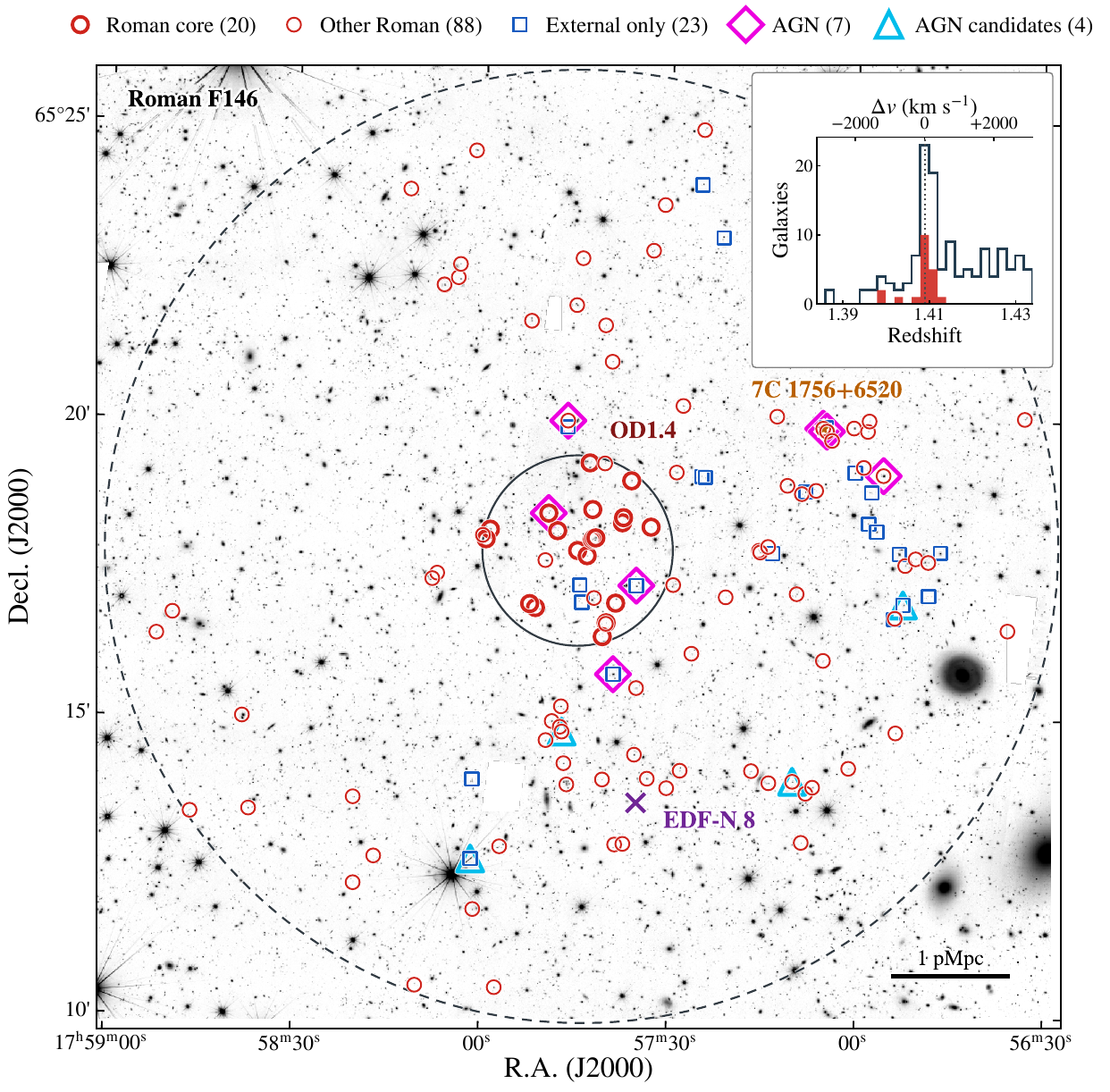}
\caption{Sky distribution of galaxies around OD1.4 overlaid on the Roman F146 cutout. Thick and thin red circles mark the 20
core members and the other 88 Roman-selected members, respectively. Blue squares indicate 23 additional galaxies with spectroscopic
redshifts from the literature and DESI. Magenta diamonds mark the seven AGN. Cyan triangles mark four AGN candidates. The radio galaxy 7C\,1756+6520 (orange star)
and AGN.1354 overlap at this scale. The purple cross marks EDF-N~8, a concentration of passive galaxy candidates identified by \citet{mai2025}. Solid and dashed circles indicate projected
radii of 2\,cMpc around the detection peak and 10\,cMpc around the centroid, respectively. The inset shows the redshift distribution of all 131 galaxies (black outline) and the 20 core members (red histogram). The upper x axis gives the
rest-frame velocity offset relative to the median redshift of OD1.4 ($z$\,$=$\,$1.409$), indicated by the vertical dotted line. North is up and east is left.}
\label{fig:sky}
\end{figure*}

Figure~\ref{fig:sky} shows the distribution of galaxies around OD1.4. The radio galaxy 7C\,1756+6520 lies $4\farcm5$ northwest of the OD1.4 core, corresponding to a projected distance of 5.65\,cMpc (2.34 proper Mpc). Its redshift of 1.4152 \citep{casasola2018} differs from the median redshift of the OD1.4 core by $\sim780$\,\kms.

At a projected separation of $4\farcm4$ to the south of OD1.4, \citet[][their Table~B.4]{mai2025} identified a concentration of 15 passive galaxy candidates within $1\arcmin$ of R.A. $=269\fdg39637$, decl. $=+65\fdg22664$ (EDF-N~8). They did not report a redshift for this overdensity.

To cover both positions, we extended our search to 10\,cMpc and $|\Delta v|<3000$\,\kms\ relative to the core centroid and median redshift. We find 108 galaxies, including the 20 core members, compared with 63 expected ($\delta_{\rm gal}=0.71$), suggesting that OD1.4
extends well beyond its compact core. Their spatial distribution and redshift histogram are shown in Figure~\ref{fig:sky}. Table~\ref{tab:members} and Table~\ref{tab:extended_members} list the positions and properties of the 20 core members and the 88 additional Roman-selected members, respectively. 

In addition to OD1.4, we identify a concentration of galaxies around the radio galaxy 7C\,1756+6520. Only seven of our 108 Roman-selected members overlap with previously reported members of the protocluster associated with the radio galaxy. We also identify a concentration of emission-line galaxies near EDF-N 8. Combining our Roman-selected sample 
with galaxies with spectroscopic redshifts from the literature, we identify a total of 131 candidate members of this extended protocluster system.

\subsection{AGN in the OD1.4 complex}\label{sec:agn}

We cross-matched the Roman sample within $1\arcsec$ with the spectroscopic samples of \citet{galametz2010} and \citet{casasola2018}, the mid-infrared AGN candidates of \citet{galametz2009}, and the DESI DR1 AGN/Galaxy Classification Value-Added Catalog \citep{desiDR1,juneauprep}. We include spectroscopically identified AGN from the literature, DESI quasars, and sources with the DESI broad-line flag. We count sources selected only by their mid-infrared colors separately.

Seven of the 131 spectroscopic members (5.3\%) host  AGN, six of which were previously identified. These include the radio galaxy 7C\,1756+6520 (301859) and its close companion AGN.1354 (301303). \citet{galametz2010} detected [\ion{Ne}{5}] emission in the radio galaxy and broad \ion{Mg}{2} emission in its companion, measuring redshifts of 1.4156 and 1.4153, respectively. Four additional sources (302979, 292948, 271017, and
254486) are identified as quasars by QuasarNet in the
DESI DR1 AGN/Galaxy Classification Value-Added Catalog
\citep{desiDR1,juneauprep}. The first three were
previously identified as AGN by \citet{galametz2010}
(sBzK.7556, AGN.1317, and sBzK.5860, respectively)
based on their broad \ion{Mg}{2} emission. J.~Zhang et al. (in preparation) identify a previously
unreported AGN in core member 285026 based on broad
H$\alpha$ emission in its Roman grism spectrum. 
% Five of the seven AGN exhibit broad H$\alpha$ emission in their Roman grism spectra (J.~Zhang et al., in preparation). Four of these (285026, 292948, 301303, and 302979) belong to the Roman-selected sample. Source 271017 is included in the expanded sample of 131 spectroscopic members based on its DESI redshift, as its Roman grism redshift does not satisfy our quality criteria.

Among the 131 member galaxies, we identify four additional AGN candidates. Source 233701
exhibits tentative broad H$\alpha$ emission in its Roman grism spectrum (J.~Zhang et al., in preparation). The remaining three are selected by their mid-infrared colors, including AGN.1110 \citep{galametz2009,casasola2018} and two WISE-selected sources (243341 and DESI~39633446330436504, which has no counterpart in the RomanXYZ catalog) from the DESI DR1 AGN/Galaxy Classification Value-Added Catalog \citep{desiDR1,juneauprep}.
Including these candidates increases the AGN fraction
to 8.4\% (11/131).

Extending the velocity interval to $|\Delta v|<5000$~km~s$^{-1}$ while retaining the projected 10~cMpc aperture reveals three additional broad H$\alpha$ emitters (298027, 190203, and
189553) at $z=1.3775$, 1.4375, and 1.4386, respectively (J.~Zhang et al., in preparation). Two of these sources (298027 and 190203) were previously identified as quasars by DESI \citep{desiDR1}. We also recover the mid-infrared AGN candidate 293287 (AGN.1206 in \citealt{galametz2010}) at $z=1.4371$ \citep{casasola2018}. All four sources have velocity offsets of $3500\lesssim|\Delta v|\lesssim4000$~km~s$^{-1}$ relative to OD1.4, beyond our adopted membership criterion. 
%Three of these sources lie at $z\simeq1.437$, coinciding in redshift with the subgroup previously identified by \citet{galametz2010}.

\subsection{X-ray Observations}

We searched for archival X-ray observations covering OD1.4 and found only the ROSAT All-Sky Survey (RASS; \citealt{voges1999}), with a mean exposure of 15.2\,ks within $2\arcmin$ of the OD1.4 centroid. We find no significant X-ray excess within $2\arcmin$ ($\sim2.5$\,cMpc) of OD1.4, 7C~1756+6520, or EDF-N~8. Assuming an APEC plasma with $kT=3.85$\,keV and a metallicity of $0.4\,Z_\odot$, we derive a 99.73\% upper limit on the rest-frame 0.1--2.4\,keV luminosity of $L_{\rm X}<4.6\times10^{44}$\,erg\,s$^{-1}$ for OD1.4. Deeper X-ray observations with higher angular resolution are needed to detect or constrain diffuse emission from the hot intracluster medium and to assess the dynamical state of the system.

\begin{deluxetable*}{lcccccrrr}
\tabletypesize{\footnotesize}
\tablecaption{Core members of OD1.4\label{tab:members}}
\tablehead{
\colhead{ID} & \colhead{R.A.} & \colhead{Decl.} & \colhead{$z_{\rm best}$} &
\colhead{Line} & \colhead{F146} & \colhead{$\Delta v$} &
\colhead{$\log_{10}(M_\star/M_\odot)$} & \colhead{$\mathrm{SFR}_{100}$} \\
\colhead{} & \colhead{(deg)} & \colhead{(deg)} & \colhead{} &
\colhead{} & \colhead{(AB mag)} &
\colhead{(km\,s$^{-1}$)} & \colhead{} & \colhead{($M_\odot\,\mathrm{yr}^{-1}$)}}
\startdata
277802 & 269.436727 & 65.296978 & 1.411 & \ha & 23.52 & $+280$ & 9.72 & 7.94 \\
276806 & 269.430308 & 65.295568 & 1.409 & \ha & 22.50 & $-29$ & 10.13 & 15.43 \\
716054 & 269.426887 & 65.300139 & 1.400 & \OIII & 23.28 & $-1124$ & \nodata & \nodata \\
280229 & 269.425844 & 65.300462 & 1.409 & \OIII & 22.75 & $-19$ & 9.32 & 18.99 \\
280304 & 269.424630 & 65.300561 & 1.411 & \ha & 20.53 & $+305$ & 11.31 & 0.62 \\
281618 & 269.450178 & 65.302464 & 1.410 & \OIII & 23.92 & $+154$ & 9.32 & 2.87 \\
285804 & 269.426859 & 65.308479 & 1.413 & \ha & 23.05 & $+552$ & 9.96 & 12.03 \\
285026$^{\dagger}$ & 269.456245 & 65.307360 & 1.408 & [\ion{N}{2}] & 22.07 & $-91$ & 10.57 & 38.36 \\
283280 & 269.406900 & 65.304850 & 1.409 & \ha & 23.00 & $+54$ & 9.33 & 10.25 \\
284292 & 269.406222 & 65.306289 & 1.408 & \OIII & 24.49 & $-114$ & 8.84 & 1.29 \\
267754 & 269.410962 & 65.282379 & 1.400 & \ha & 24.93 & $-1143$ & 8.27 & 1.19 \\
266773 & 269.464514 & 65.280921 & 1.408 & \OIII & 23.59 & $-56$ & 9.30 & 5.98 \\
267500 & 269.468409 & 65.282018 & 1.408 & \ha & 22.95 & $-158$ & 10.22 & 8.01 \\
282484 & 269.387744 & 65.303705 & 1.410 & \ha & 23.10 & $+95$ & 9.98 & 15.11 \\
264038 & 269.417194 & 65.276857 & 1.409 & \OIII & 23.22 & $+19$ & 8.81 & 3.99 \\
291567 & 269.401013 & 65.316610 & 1.410 & \ha & 22.21 & $+77$ & 10.18 & 25.10 \\
294987 & 269.428949 & 65.321504 & 1.410 & \OIII & 24.01 & $+170$ & 9.07 & 2.52 \\
261527 & 269.419681 & 65.273005 & 1.411 & \ha & 24.40 & $+201$ & 8.95 & 1.89 \\
281754 & 269.495217 & 65.302680 & 1.409 & \ha & 21.75 & $-27$ & 10.66 & 155.86 \\
279921 & 269.497994 & 65.299997 & 1.402 & \ha & 22.78 & $-804$ & 9.25 & 12.54
\enddata
\tablecomments{IDs and spectroscopic redshifts are from the RomanXYZ v1.0p catalog \citep{zhu_romanxyzI_2026}.
Line denotes the feature used to measure the redshift. We compute $\Delta v$ from unrounded redshifts relative to the core median, $z=1.4089195$.
We report posterior medians of the stellar mass and the star formation rate averaged over the past 100\,Myr from fits to available HSC, Roman, Euclid, and Spitzer/IRAC photometry, excluding F146.
Both IRAC bands enter all 19 fits. Four sources (277802, 285804, 267500, and 264038) pass a stricter IRAC quality screen. The remaining fits may be affected by blending or profile residuals.
Only three bands remain for 716054, below our five-band minimum.
The dagger marks the broad-line AGN 285026. Its fit includes no AGN component, so its inferred host properties are uncertain.}
\end{deluxetable*}

\begin{figure*}[t]
\centering
\includegraphics[width=\textwidth]{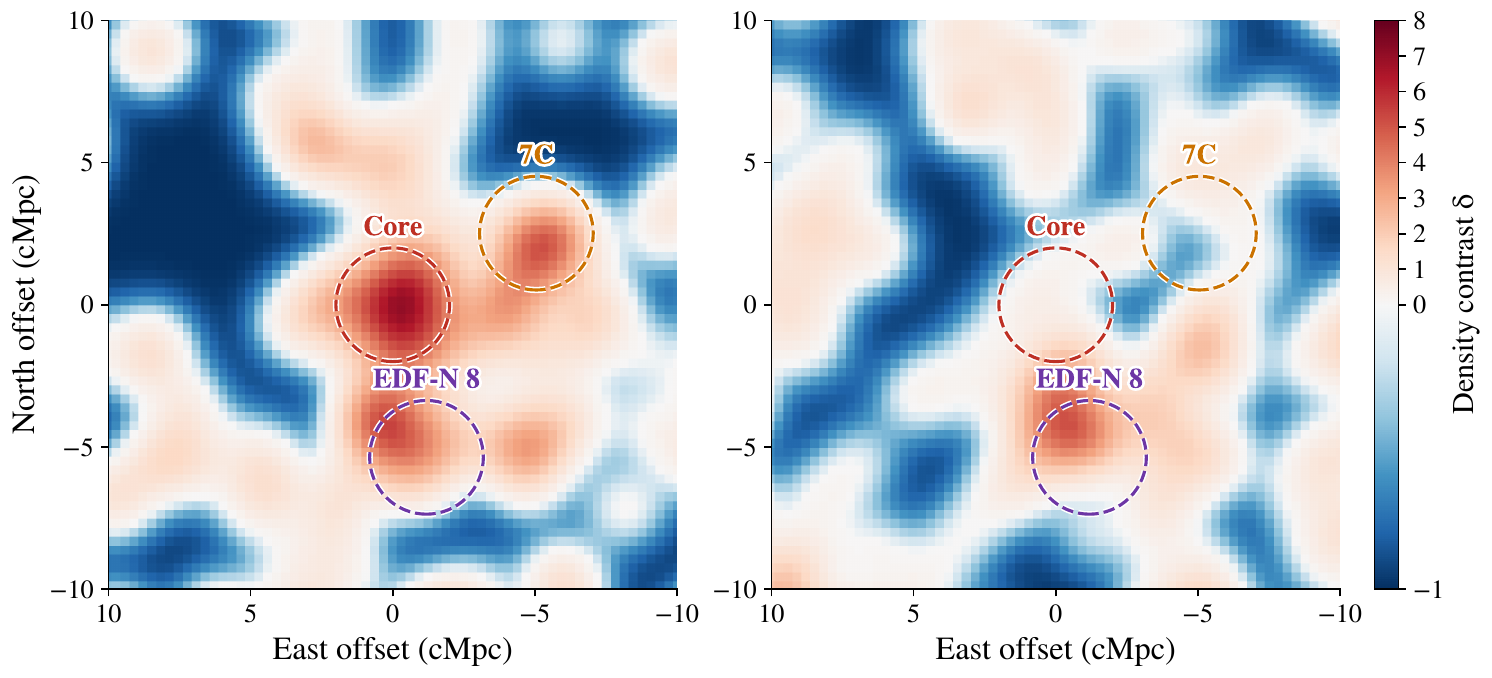}
\caption{Density contrast of Roman grism-selected emission-line galaxies
(left panel) and sSFR-selected quiescent galaxy candidates
(right panel). The grism sample includes galaxies within
$\pm3000$\,\kms\ of $z=1.408920$, while quiescent candidates
are selected from the photometric sample with
$|z_{\rm phot}-1.41|<0.17$.
Both maps are smoothed with a Gaussian kernel of
$\sigma=1$\,cMpc and normalized by the local surface density
of sources outside the corresponding redshift interval.
Dashed circles mark the 2\,cMpc apertures centered on the
OD1.4 core, 7C\,1756+6520, and EDF-N~8.
North is up and east is left.
The strongest overdensity of emission-line galaxies occurs
at the OD1.4 core, whereas the strongest overdensity of
quiescent galaxy candidates lies near EDF-N~8.}
\label{fig:photoz_density}
\end{figure*}

\section{Discussion}\label{sec:discussion}
\subsection{Enhanced AGN activity in OD1.4}\label{sec:environment}

The environmental dependence of AGN activity appears
to evolve with redshift. While luminous AGN are less
common in nearby galaxy clusters than in the field,
comparable or enhanced AGN fractions have been reported
in clusters and protoclusters at $z\gtrsim1$
\citep{martini2013,krishnan2017,tozzi2022,zou_cosmos_2026}.
Such an enhancement may reflect the greater availability
of cold gas and more frequent galaxy interactions in
assembling structures, both of which can facilitate
gas inflows toward central supermassive black holes.

To assess whether AGN activity is enhanced in OD1.4,
we use the catalog of broad H$\alpha$ emitters
identified from Roman grism spectroscopy by
J.~Zhang et al. (in preparation).
Four of the 108 Roman-selected members (3.7\%) are
classified as broad-line AGN, compared with
approximately 1\% of field galaxies at $1.3<z<1.5$
matched in F146 magnitude and grism depth.
The elevated broad-line AGN fraction suggests that
the dense environment of OD1.4 may favor black hole
growth during the early stages of cluster assembly.
However, with only four broad-line AGN identified through Roman grism spectroscopy in OD1.4, the difference in AGN fraction relative to the field is not statistically significant. A larger sample of similarly selected overdensities will be needed to establish whether such an enhancement is common at this epoch.

\citet{casasola2018} reported a high AGN fraction of
${\sim}23\%$ (7/31) in the overdensity surrounding
7C\,1756+6520, substantially higher than the 5.3\%
(7/131) measured in our expanded spectroscopic sample. This difference may partly reflect the preferential selection of known AGN and AGN candidates for spectroscopic follow-up \citep{galametz2010,casasola2018}, as well as
differences in spatial coverage and membership criteria. The wide-field slitless spectroscopy provided by Roman allows us to identify a substantially larger population of member galaxies without prior selection based on AGN activity, providing a more comprehensive census of the galaxy population in OD1.4.

\subsection{Galaxy populations across the three overdensities}\label{sec:nodes}
Our overdensity search using Roman grism spectroscopy reveals
a concentration of emission-line galaxies at the core of OD1.4.
However, this approach preferentially selects star-forming
galaxies and may miss quiescent galaxies whose spectra are
dominated by absorption features.

We therefore search for quiescent galaxy candidates using
specific star formation rates (sSFRs) derived from SED fitting.
We select galaxies with F146 AB magnitudes between 20 and 24.5 and $|z_{\rm phot}-1.41|<0.17$, where the adopted redshift
half-width corresponds to approximately twice the photometric
redshift scatter at $z=1.41$ \citepalias{zhu_romanxyzI_2026}.
We classify galaxies as quiescent candidates if their $\mathrm{sSFR}_{100}$ is below
$0.2/t_{\rm age}(z)$, where $\mathrm{sSFR}_{100}$ is the star formation rate averaged over the past 100 Myr divided by the stellar mass, and $t_{\rm age}(z)$ is the
age of the Universe at the adopted redshift.
At $z=1.41$, this criterion corresponds to
$\mathrm{sSFR}_{100}\lesssim4.4\times10^{-11}\,{\rm yr}^{-1}$.

Figure~\ref{fig:photoz_density} compares the spatial
distributions of the sSFR-selected quiescent candidates
and the emission-line galaxies identified through Roman
grism spectroscopy. Table~\ref{tab:nodes} presents the
observed and expected counts of grism-selected galaxies,
photometrically selected galaxies, and quiescent galaxy
candidates within 2\,cMpc of each of the three positions.
% We find a prominent concentration of quiescent galaxy
% candidates near EDF-N~8, where the Euclid Collaboration
% previously reported a projected overdensity of 15 passive
% galaxy candidates within $1\arcmin$ \citep{mai2025}.

\begin{deluxetable*}{lrrrrrrrrr}
\tabletypesize{\small}
\tablecaption{Galaxy counts within 2 cMpc of the three density peaks\label{tab:nodes}}
\tablehead{
\colhead{Position} &
\colhead{$N_{\rm grism}$} &
\colhead{$\langle N_{\rm grism}\rangle$} &
\colhead{$\delta_{\rm grism}$} &
\colhead{$N_{\rm phot}$} &
\colhead{$\langle N_{\rm phot}\rangle$} &
\colhead{$\delta_{\rm phot}$} &
\colhead{$N_Q$} &
\colhead{$\langle N_Q\rangle$} &
\colhead{$\delta_Q$}}
\startdata
OD1.4 core & 23 & 4.06 & 4.67 & 56 & 30.56 & 0.83 & 4 & 3.27 & 0.22 \\
7C\,1756+6520 & 12 & 2.96 & 3.05 & 40 & 27.42 & 0.46 & 2 & 2.64 & $-0.24$ \\
EDF-N~8 & 10 & 3.30 & 2.03 & 73 & 28.74 & 1.54 & 11 & 3.06 & 2.59
\enddata
\tablecomments{The grism sample uses
$|\Delta v|<3000$\,\kms\ at all three positions.
$N_{\rm phot}$ counts all galaxies in the photometric
sample, while $N_Q$ is the number of sSFR-selected quiescent
candidates. The expected counts are the means in depth-matched
comparison apertures with the corresponding selection
criteria.}
\end{deluxetable*}

Among the three concentrations, the OD1.4 core exhibits
the largest overdensity of emission-line galaxies
($\delta_{\rm grism}=4.67$). However, we identify only
four quiescent galaxy candidates within 2\,cMpc of its
center, consistent with the 3.27 expected from the field.
Similarly, we find no significant excess of quiescent
galaxy candidates around 7C\,1756+6520, with two candidates
compared with 2.64 expected ($\delta_Q=-0.24$).
In contrast, EDF-N~8 exhibits an excess of both emission-line
galaxies and quiescent galaxy candidates.
In particular, we identify 11 quiescent galaxy candidates
within 2\,cMpc, compared with 3.06 expected
($\delta_Q=2.59$). These differences suggest that galaxy groups with distinct
galaxy populations may coexist within the same assembling
protocluster complex.

The association of the quiescent galaxy candidates at
EDF-N~8 with OD1.4 remains uncertain owing to the limited
precision of photometric redshifts. Of the 11 candidates,
only one has a secure grism redshift of $z=1.4275$.
If these galaxies are physically associated with OD1.4,
the spatial offset between the strongest concentrations
of emission-line galaxies and quiescent galaxy candidates
may indicate that galaxy groups at different evolutionary
stages coexist within the same assembling large-scale
structure. Further spectroscopy is needed to establish
the membership of the quiescent galaxy candidates and
confirm this interpretation.

\subsection{Comparison with cosmological simulations}\label{sec:um}

To investigate the abundance and fate of systems like OD1.4, we use UniverseMachine DR1 \citep{behroozi2019} and the
Bolshoi--Planck merger trees
\citep{rodriguezpuebla2016,behroozi2013trees}.
We approximated the Roman emission-line sample with
$M_\star\geq10^{8.5}\,M_\odot$ and
$\mathrm{SFR}>4\,M_\odot\,{\rm yr}^{-1}$. These cuts correspond approximately to the fifth percentile in stellar mass and half the median SFR of field galaxies at $1.36<z<1.46$.

\subsubsection{Halo masses}
To match the observed core richness to within one galaxy, we selected simulated systems at $z=1.41$ with 19--21 core members and 87--129 galaxies within 10\,cMpc. We defined the dominant halo as the host of the largest number of core members and retained the closest richness match for each
distinct halo. 

\begin{figure*}[t]
\centering
\includegraphics[width=0.73\textwidth]{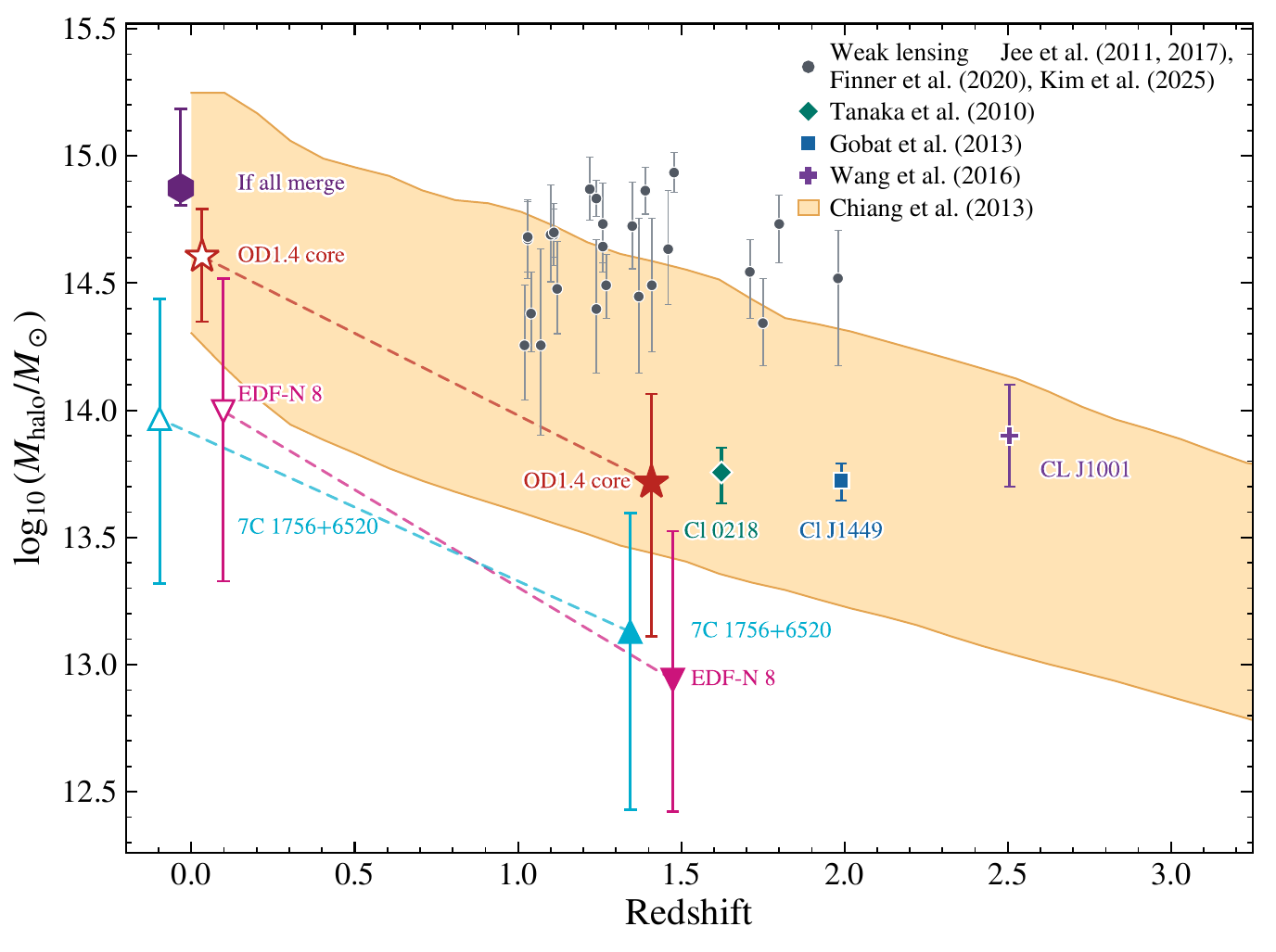}
\caption{Dark matter halo mass as a function of redshift. The filled red star shows the virial mass of OD1.4 core at $z$\,=\,1.41.
The filled cyan and pink triangles show the corresponding estimates for the galaxy concentrations around 7C\,1756+6520 and at EDF-N~8, respectively. Open symbols show the virial masses of their descendants at $z$\,$=$\,0. Dashed lines connect the masses at the two epochs. The purple hexagon marks the estimated virial mass of the
cluster that would form if all three groups merged by $z$\,=\,0.
Error bars on the simulated masses span the 16th--84th percentiles.
The yellow band shows the predicted growth of halos that become galaxy clusters by $z=0$ \citep{chiang2013}. Other symbols show cluster masses inferred from weak lensing \citep{jee2011,jee2017,finner2020,kim2025},
X-ray observations \citep{tanaka2010,gobat2013}, and
multiple tracers \citep{wang2016}. 
}
\label{fig:um}
\end{figure*}

The median virial mass of the dominant halos grows from
$5.2\times10^{13}\,M_\odot$ at $z$\,$=$\,$1.41$ to
$4.0\times10^{14}\,M_\odot$ at $z$\,$=$\,0 (Figure~\ref{fig:um}).
Varying the
SFR cut from 2 to $5\,M_\odot\,{\rm yr}^{-1}$ changes the descendant mass by less than 4\%. 

OD1.4 is the only system we find with a core galaxy excess
this large in the $1.09\,{\rm deg}^2$ Roman field at $1<z<2$.
This single detection corresponds to an observed comoving
number density of $8.1\times10^{-8}\,{\rm cMpc}^{-3}$.
For comparison, the cumulative halo mass function of
\citet{rodriguezpuebla2016} gives the same number density at
$z=0$ for clusters with $M_{\rm vir}\gtrsim1.4\times10^{15}\,M_\odot$.
This mass threshold exceeds the median descendant mass of our
simulated analogs. Our grism search favors emission-line galaxies
and may miss equally massive systems dominated by quiescent
galaxies. Such incompleteness would lower the observed number
density and bias the corresponding mass threshold high. Given
the single detection and uncertain completeness, we cannot
place a firm lower limit on the descendant mass of OD1.4 from
its abundance alone.

Applying a similar analysis to the emission-line galaxy
concentrations around 7C\,1756+6520 and EDF-N~8, we infer halo masses of $1.3\times10^{13}$ and
$8.7\times10^{12}\,M_\odot$, respectively, at $z=1.41$.
Both are lower than that inferred for the OD1.4 core.
Their simulated counterparts have descendant masses
of $\sim10^{14}\,M_\odot$ at $z=0$, suggesting that these
concentrations may evolve into massive galaxy groups or
low-mass clusters.

\subsubsection{How common are similar structures?}
We constructed 1,296 overlapping mock Roman fields of $1.09\,{\rm deg}^2$
each at $1$\,$<$\,$z$\,$<$\,2, matching the survey depth, redshift
distribution, and grism errors. To mimic redshift failures and interlopers in the grism sample, we reassigned 30\% of the mock redshifts at random among galaxies in regions of similar depth, which reproduces the observed distribution of neighbor counts.

In 335 mock fields, at least one peak matched or exceeded the
observed core excess and both richness thresholds
(20 galaxies within 2\,cMpc and 108 within 10\,cMpc).
Of these, 289 also contained two additional concentrations
with at least 16 and 18 non-core galaxies in 3\,cMpc apertures.
We required distinct dominant halos and counted each galaxy
once within 10 projected cMpc and $|\Delta v|<3000$\,\kms\
of the core. Thus, 22.3\% of all mock fields met all criteria, suggesting that structures with comparable galaxy
concentrations are relatively common at $1<z<2$.
However, OD1.4 also contains four spectroscopically
confirmed quasars and a powerful radio galaxy.
Requiring the presence of these luminous quasars would
likely reduce the inferred frequency, although our
mock catalogs do not model AGN activity and therefore
cannot quantify this effect.

\subsubsection{Will the three concentrations form one cluster?}
Our simulations suggest that the core of OD1.4 is still assembling
at $z=1.41$. The dominant halo hosts a median of only 21\% of
the core galaxies at this epoch, but its descendant contains
77\% of the original core members by $z=0$, compared with just
31\% of the galaxies within a projected radius of 10\,cMpc.
These results suggest that the core is likely to evolve into
a single massive cluster, while much of the surrounding structure
will remain outside it.

In most simulated analogs, at least one of the two neighboring
concentrations remains outside the core's descendant halo
by $z=0$. Thus, despite their projected proximity, it remains
uncertain whether OD1.4, 7C\,1756+6520, and EDF-N~8 will
merge into a single cluster. If all three concentrations
do merge, our simulations predict a median descendant virial
mass of $7.5\times10^{14}\,M_\odot$.

\section{Summary}\label{sec:summary}

In this study, we report the discovery of a protocluster complex, RomanXYZ-J269-OD1.4, in the EDF-N field at $z\sim1.4$.

\begin{enumerate}

\item  Using Roman slitless spectroscopy of EDF-N, we identified the core of OD1.4, an overdensity of 20 emission-line galaxies at $z=1.409$ within a projected radius of 2 cMpc and $|\Delta v|<1500$\,\kms. Expanding our selection to a projected radius of 10\,cMpc and a velocity offset of $|\Delta v|<3000$\,\kms, we identified 108 spectroscopic members. The expanded sample reveals two additional galaxy concentrations, one surrounding the radio galaxy 7C\,1756+6520, previously reported to be associated with a protocluster \citep{casasola2018}, and another near the projected overdensity peak reported by \citet{mai2025}. Including spectroscopically confirmed members from the literature brings the total to 131 galaxies.

\item We identified seven spectroscopically confirmed AGN among
the 131 members of OD1.4, including one previously unreported
AGN revealed by Roman grism spectroscopy in the OD1.4 core.
Four of the 108 Roman-selected members are broad-line AGN.
The broad-line AGN fraction (3.7\%) is approximately four
times that of matched field galaxies at $1.3<z<1.5$,
suggesting possible enhanced AGN activity during the early
stages of cluster assembly.

\item At EDF-N~8, 5.50\,cMpc south of OD1.4, we find 11
sSFR-selected quiescent candidates within 2\,cMpc,
compared with 3.06 expected. This projected excess
coincides with a concentration of passive galaxy
candidates reported by Euclid. Emission-line galaxies
at $z\simeq1.41$ also cluster along this line of sight,
but whether the two populations belong to the same
structure remains uncertain.

\item We find that 22.3\% of the UniverseMachine mock Roman fields spanning $1<z<2$ contain an overdensity at least as
rich as OD1.4 on both the 2 and 10\,cMpc scales, with two
additional projected galaxy concentrations. The dominant
halo in the OD1.4 core has an estimated virial mass of
$5.2\times10^{13}\,M_\odot$ at $z=1.41$ and is likely to
become part of a galaxy cluster with $M_{\rm vir}\sim4\times10^{14}\,M_\odot$ by $z=0$.
Whether the three concentrations will merge into a single
cluster by $z=0$ remains uncertain. If they do, we estimate
that the resulting cluster will have a virial mass of
$\sim7.5\times10^{14}\,M_\odot$.

\end{enumerate}

The discovery of OD1.4 core and the complex demonstrates the power of Roman slitless spectroscopy to reveal concentrations of emission-line galaxies that may be overlooked by
earlier surveys. With its combination
of wide-area coverage, sensitivity, and redshift precision, Roman
is uniquely suited to systematically identify and map the
three-dimensional distribution of galaxy overdensities at cosmic
noon. Its grism redshift precision ($\sim270$\,\kms) may further
enable measurements of the velocity dispersions of massive,
gravitationally bound clusters, offering the prospect of tracing
cluster assembly across a wide range of evolutionary stages.

% However, Roman grism spectroscopy preferentially selects
% emission-line galaxies. Complementary multiwavelength imaging
% would help distinguish quiescent galaxies from dusty
% star-forming galaxies, while absorption-line spectroscopy
% would establish whether the quiescent candidates near EDF-N~8
% belong to the same large-scale structure as OD1.4.

\begin{acknowledgments}
Z.M., Y.Z., E.E., and C.N.A.W.\ acknowledge support from the NIRCam Science Team contract to the University of Arizona, NAS5-02105. Y.Z.\ is also supported by JWST Program \#6434. T.E., F.H.-P., E.K., Y.-H.H., E.M., and J.X.\ are supported by NASA Roman WFS 22-ROMAN22-0016. L.C.K.\ acknowledges the support of a Royal Society University Research Fellowship (grant number URF$\backslash$R1$\backslash$251793). A.J.B.\ acknowledges funding from the ``FirstGalaxies'' Advanced Grant from the European Research Council (ERC) under the European Union's Horizon 2020 research and innovation program (Grant agreement No.~789056).
We thank the Roman Project and the teams who planned, executed, and processed the commissioning observations, and the NEXUS team for the NIRSpec redshifts. This work is based on observations made with the NASA Nancy Grace Roman Space Telescope. Roman is supported by NASA's Science Mission Directorate. The data were obtained from the Mikulski Archive for Space Telescopes at the Space Telescope Science Institute, which is operated by the Association of Universities for Research in Astronomy, Inc., under NASA contract NAS5-26555 for Roman. These observations are associated with the Commissioning Program, PIDs 1012, 1015, 1028, 1033, 1034, 1042, and 1096.
This research used data obtained with the Dark Energy Spectroscopic Instrument (DESI). DESI construction and operations is managed by the Lawrence Berkeley National Laboratory. This material is based upon work supported by the U.S. Department of Energy, Office of Science, Office of High-Energy Physics, under Contract No. DE--AC02--05CH11231, and by the National Energy Research Scientific Computing Center, a DOE Office of Science User Facility under the same contract. Additional support for DESI was provided by the U.S. National Science Foundation (NSF), Division of Astronomical Sciences under Contract No. AST-0950945 to the NSF's National Optical-Infrared Astronomy Research Laboratory; the Science and Technology Facilities Council of the United Kingdom; the Gordon and Betty Moore Foundation; the Heising-Simons Foundation; the French Alternative Energies and Atomic Energy Commission (CEA); the National Council of Humanities, Science and Technology of Mexico (CONAHCYT); the Ministry of Science and Innovation of Spain (MICINN), and by the DESI Member Institutions: \url{www.desi.lbl.gov/collaborating-institutions}. The DESI collaboration is honored to be permitted to conduct scientific research on I'oligam Du'ag (Kitt Peak), a mountain with particular significance to the Tohono O'odham Nation. Any opinions, findings, and conclusions or recommendations expressed in this material are those of the author(s) and do not necessarily reflect the views of the U.S. National Science Foundation, the U.S. Department of Energy, or any of the listed funding agencies.
This work has made use of data from the European Space Agency (ESA) mission Euclid (\url{https://www.cosmos.esa.int/euclid}), processed by the Euclid Consortium (\url{https://www.euclid-ec.org/}). This work is based in part on observations made with the Spitzer Space Telescope, which was operated by the Jet Propulsion Laboratory, California Institute of Technology, under a contract with NASA. This work uses data collected at the Subaru Telescope, which is operated by the National Astronomical Observatory of Japan. This research has made use of data from the ROSAT All-Sky Survey.
This manuscript benefited from language editing with GPT-6.3 (OpenAI), and the development of RomanXYZ was assisted by Claude Code with Claude Opus 5.5 (Anthropic). The authors have reviewed and verified the content presented in this paper.
We respectfully acknowledge the University of Arizona is on the land and territories of Indigenous peoples. Today, Arizona is home to 22 federally recognized tribes, with Tucson being home to the O'odham and the Yaqui. The university strives to build sustainable relationships with sovereign Native Nations and Indigenous communities through education offerings, partnerships, and community service.
\end{acknowledgments}

\facilities{Roman(WFI), Euclid(VIS, NISP), JWST(NIRSpec), Spitzer(IRAC), Subaru(HSC), ROSAT, Mayall(DESI)}
\software{Astropy \citep{astropy2022}, RomanXYZ \citep{zhu_romanxyzI_2026}, PIMMS \citep{mukai1993}}

\clearpage
\appendix

\section{Spectra and Spectral Energy Distributions of
the OD1.4 Core Members}
\label{app:core_spectra}

Figures~\ref{fig:sed1}--\ref{fig:sed5} present the one-dimensional Roman G150 spectra of all 20 OD1.4 core members and the SED fits for the 19 members with sufficient photometric coverage, in the order listed in Table~\ref{tab:members}. As the figures show, emission line features in spectra and SED fits are broadly consistent with each other.

\newcommand{\galaxyfig}[2][0.88]{%
    \includegraphics[width=#1\linewidth]
    {figures/OD14_#2.pdf}\par
}

%--------------------------------------------------
% Figure 1
%--------------------------------------------------
\begin{figure}[!h]
    \centering
    \galaxyfig[0.74]{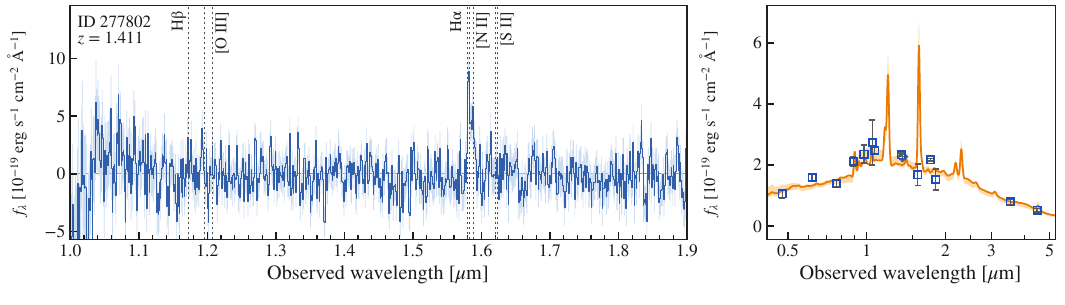}
    \galaxyfig[0.74]{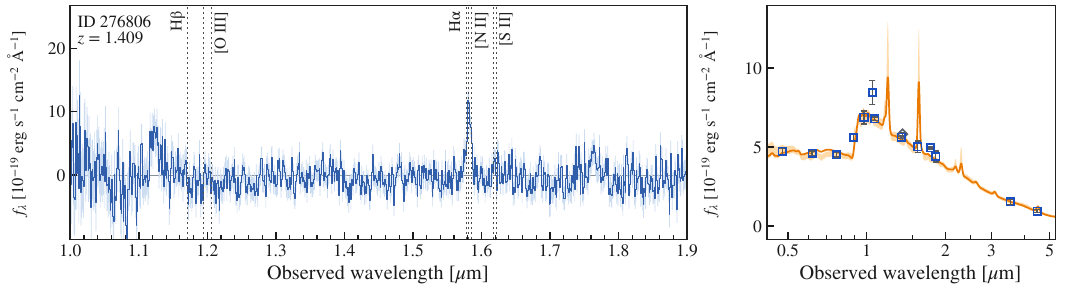}
    \galaxyfig[0.74]{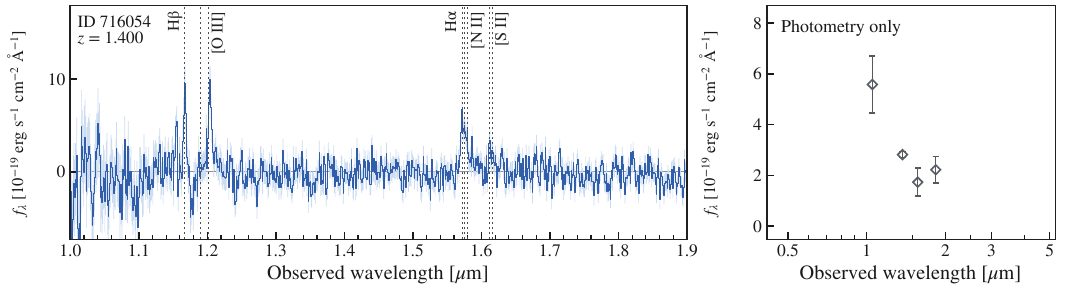}
    \galaxyfig[0.74]{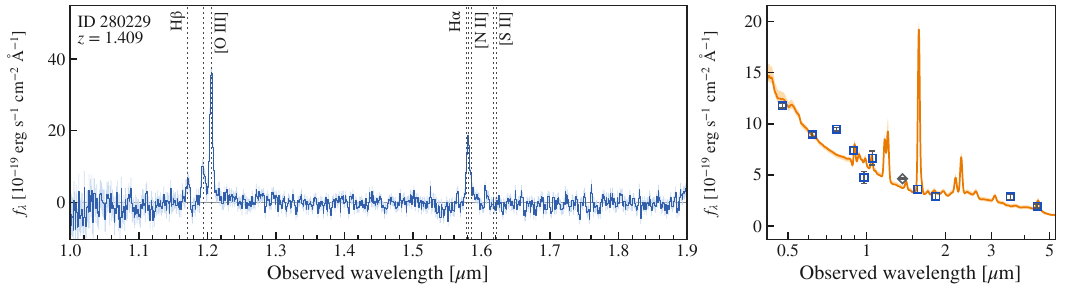}
    \caption{
    One-dimensional Roman G150 spectra (left) and
    SED fitting results (right) of the OD1.4 core members.
    The blue shaded regions indicate the $1\sigma$
    spectral uncertainties. Vertical dashed lines mark
    the expected positions of prominent emission lines
    at the adopted grism redshifts. Blue squares represent
    the photometric measurements used in the SED fitting,
    while gray diamonds indicate measurements excluded
    from the fit. The orange curves and shaded regions
    show the best-fit SEDs and the $1\sigma$ uncertainty,
    respectively. For ID~716054, we show only the available
    photometry owing to insufficient photometric coverage.
    }
    \label{fig:sed1}
\end{figure}

\clearpage

%--------------------------------------------------
% Figure 2
%--------------------------------------------------
\begin{figure}[!h]
    \centering
    \galaxyfig{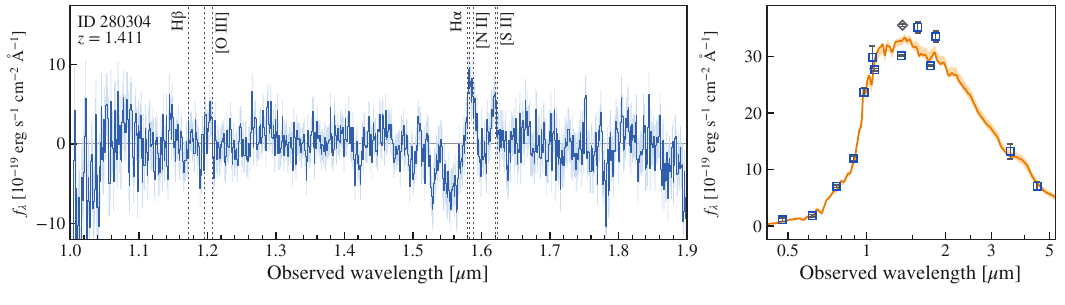}
    \galaxyfig{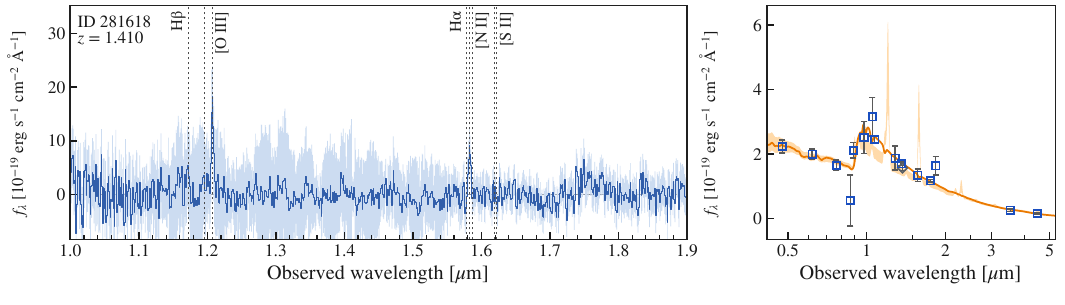}
    \galaxyfig{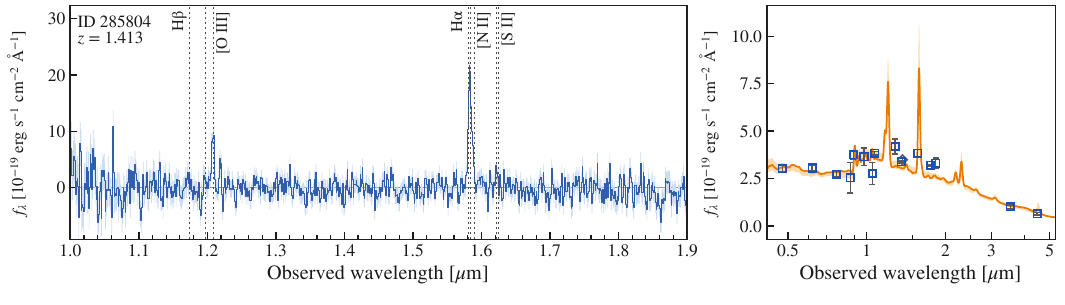}
    \galaxyfig{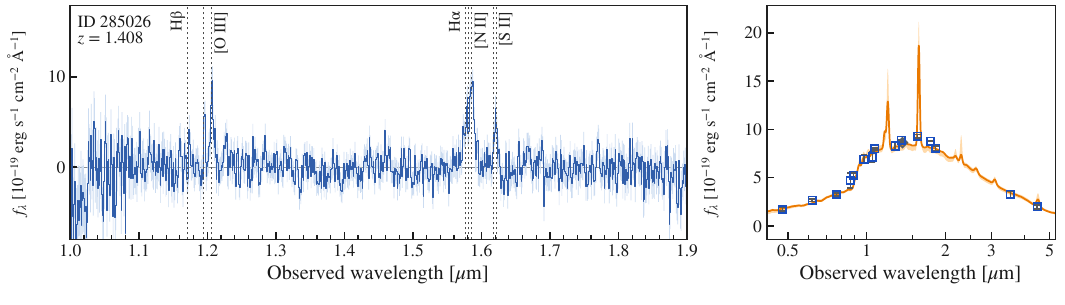}
    \caption{Same as Figure~\ref{fig:sed1} for
    core members 5--8 in Table~\ref{tab:members}.}
    \label{fig:sed2}
\end{figure}

\clearpage

%--------------------------------------------------
% Figure 3
%--------------------------------------------------
\begin{figure}[!h]
    \centering
    \galaxyfig{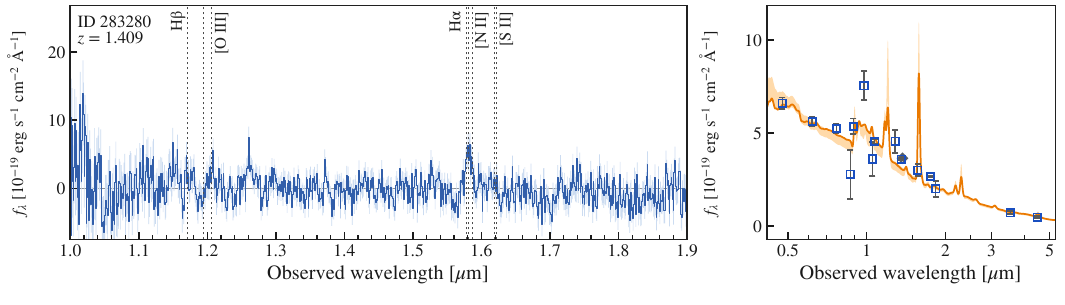}
    \galaxyfig{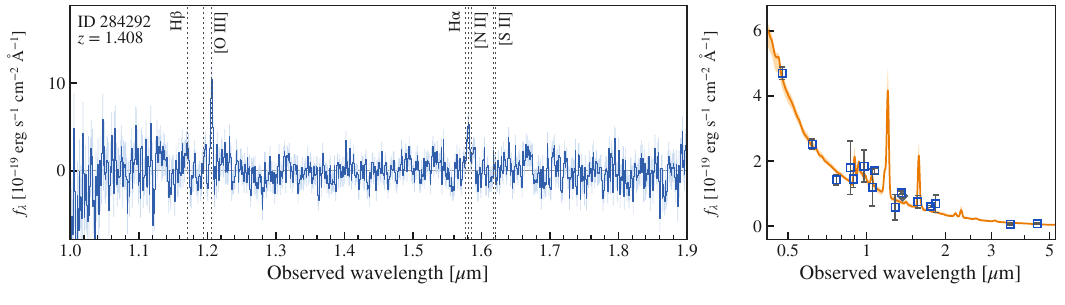}
    \galaxyfig{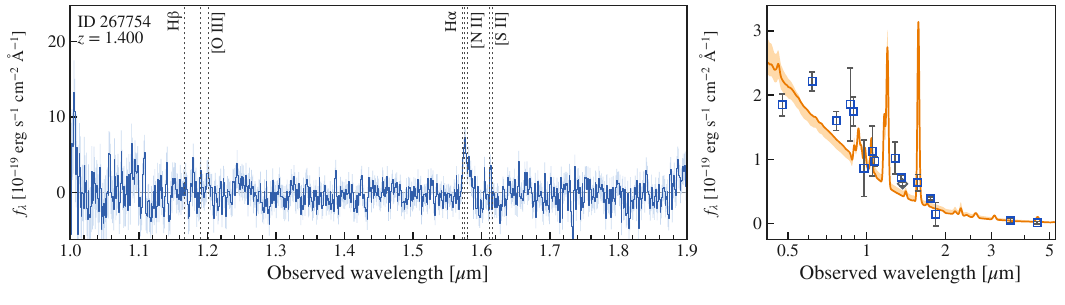}
    \galaxyfig{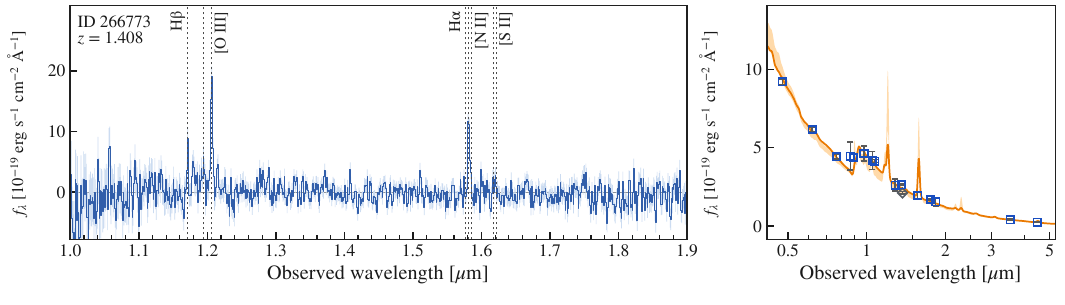}
    \caption{Same as Figure~\ref{fig:sed1} for
    core members 9--12 in Table~\ref{tab:members}.}
    \label{fig:sed3}
\end{figure}

\clearpage

%--------------------------------------------------
% Figure 4
%--------------------------------------------------
\begin{figure}[!h]
    \centering
    \galaxyfig{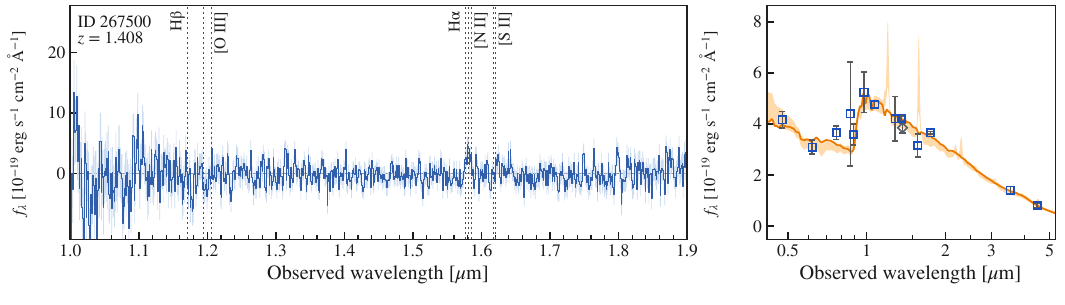}
    \galaxyfig{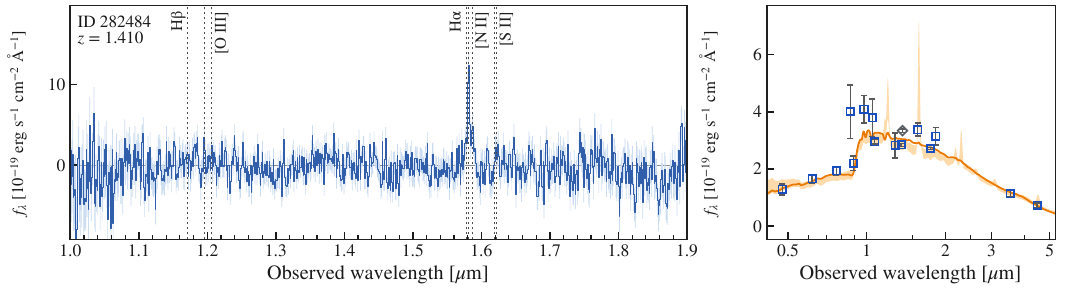}
    \galaxyfig{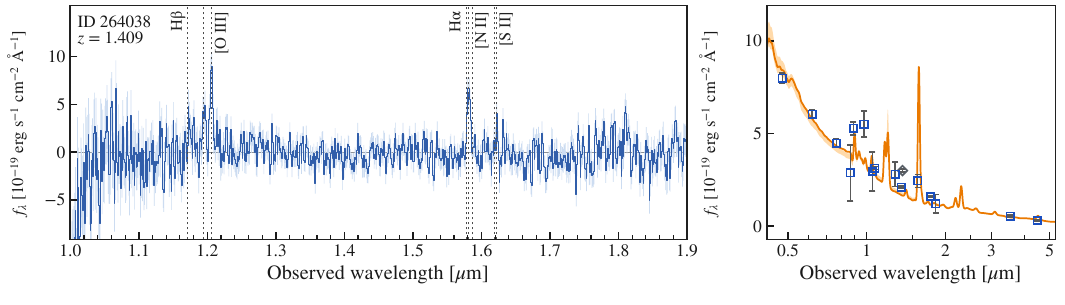}
    \galaxyfig{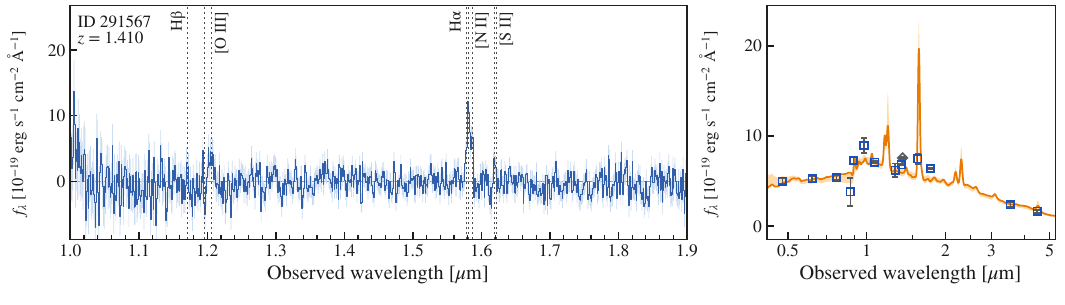}
    \caption{Same as Figure~\ref{fig:sed1} for
    core members 13--16 in Table~\ref{tab:members}.}
    \label{fig:sed4}
\end{figure}

\clearpage

%--------------------------------------------------
% Figure 5
%--------------------------------------------------
\begin{figure}[!h]
    \centering
    \galaxyfig{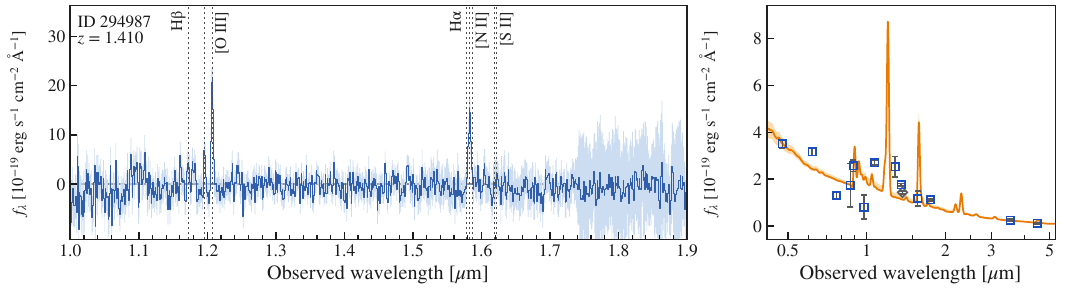}
    \galaxyfig{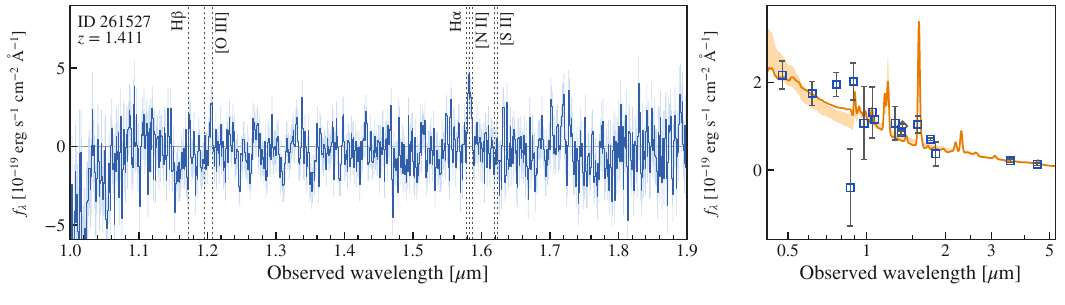}
    \galaxyfig{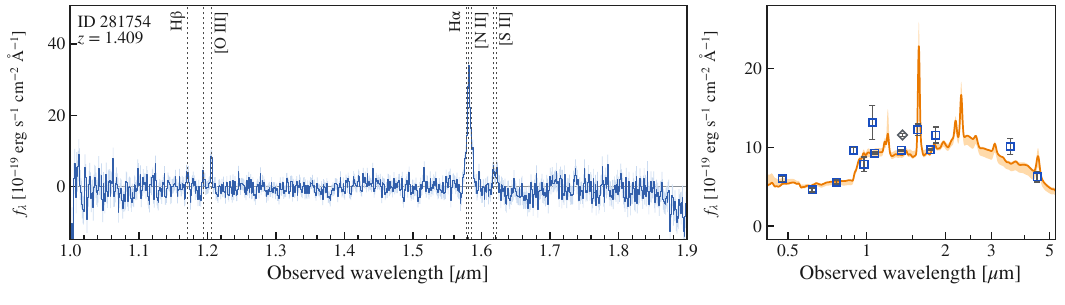}
    \galaxyfig{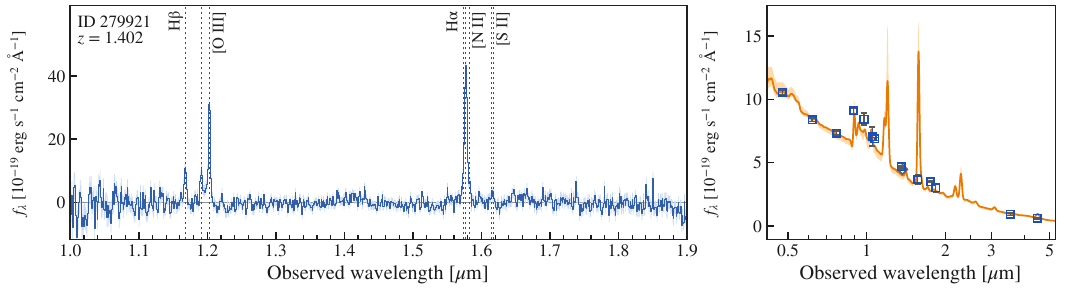}
    \caption{Same as Figure~\ref{fig:sed1} for
    core members 17--20 in Table~\ref{tab:members}.}
    \label{fig:sed5}
\end{figure}

\clearpage
\section{Additional members of the OD1.4 structure}\label{app:extended_members}

We identify 108 Roman grism members within a projected radius of
10\,cMpc of the OD1.4 centroid and $|\Delta v|<3000$\,\kms\ of
the core median redshift. Table~\ref{tab:members} lists the 20 core
galaxies. Table~\ref{tab:extended_members} lists the remaining 88
in order of increasing projected distance from the centroid.

\startlongtable
\begin{deluxetable*}{lcccccrrr}
\tabletypesize{\footnotesize\renewcommand{\arraystretch}{0.86}}
\tablecaption{Additional members of the OD1.4 structure\label{tab:extended_members}}
\tablehead{
\colhead{ID} & \colhead{R.A.} & \colhead{Decl.} & \colhead{$z_{\rm best}$} &
\colhead{Line} & \colhead{F146} & \colhead{$\Delta v$} &
\colhead{$\log_{10}(M_\star/M_\odot)$} & \colhead{$\mathrm{SFR}_{100}$} \\
\colhead{} & \colhead{(deg)} & \colhead{(deg)} & \colhead{} &
\colhead{} & \colhead{(AB mag)} &
\colhead{(km\,s$^{-1}$)} & \colhead{} & \colhead{($M_\odot\,\mathrm{yr}^{-1}$)}}
\startdata
275826 & 269.458217 & 65.294219 & 1.428 & \ha & 22.68 & $+2437$ & 9.78 & 12.00 \\
268736 & 269.425464 & 65.283760 & 1.433 & \ha & 22.57 & $+2943$ & 9.05 & 7.79 \\
714441 & 269.417398 & 65.276589 & 1.387 & \OIII & 24.63 & $-2715$ & 8.21 & 0.04 \\
294909 & 269.418919 & 65.321395 & 1.431 & \ha & 24.04 & $+2690$ & 9.46 & 0.84 \\
271419 & 269.372597 & 65.287735 & 1.411 & \OIII & 23.28 & $+210$ & 9.02 & 4.87 \\
280657 & 269.500164 & 65.301076 & 1.400 & \ha & 24.12 & $-1110$ & 8.87 & 2.52 \\
271307 & 269.372612 & 65.287574 & 1.396 & \OIII & 22.72 & $-1615$ & 9.89 & 7.83 \\
293299 & 269.370907 & 65.319035 & 1.418 & \ha & 21.85 & $+1089$ & 10.63 & 20.78 \\
302979$^{\dagger}$ & 269.443882 & 65.333246 & 1.406 & \ha & 20.74 & $-421$ & \nodata & \nodata \\
273200 & 269.530431 & 65.290373 & 1.428 & \ha & 22.88 & $+2336$ & 9.65 & 9.02 \\
251972 & 269.396758 & 65.258705 & 1.411 & \ha & 22.48 & $+201$ & 9.92 & 56.41 \\
272146 & 269.533658 & 65.288818 & 1.432 & \ha & 22.50 & $+2928$ & 9.97 & 4.61 \\
269103 & 269.337485 & 65.284290 & 1.425 & \ha & 23.79 & $+1958$ & 9.37 & 4.58 \\
713815 & 269.360043 & 65.268447 & 1.411 & \ha & 24.49 & $+257$ & \nodata & \nodata \\
248294 & 269.446816 & 65.253409 & 1.410 & \ha & 21.59 & $+169$ & 10.59 & 33.70 \\
306020 & 269.366864 & 65.337666 & 1.409 & \ha & 21.90 & $-39$ & 10.48 & 60.62 \\
245343 & 269.452824 & 65.249257 & 1.411 & \ha & 21.25 & $+260$ & 10.68 & 85.20 \\
278095 & 269.315435 & 65.297383 & 1.421 & \ha & 22.99 & $+1515$ & 9.49 & 8.23 \\
277731 & 269.314597 & 65.296894 & 1.421 & \ha & 22.80 & $+1507$ & 10.02 & 9.16 \\
244252 & 269.447437 & 65.247695 & 1.430 & \ha & 23.38 & $+2596$ & 9.29 & 5.05 \\
243341$^{\ddagger}$ & 269.446207 & 65.246344 & 1.431 & \ha & 22.62 & $+2752$ & 9.27 & 11.35 \\
278862 & 269.309378 & 65.298471 & 1.420 & \ha & 22.89 & $+1358$ & 10.09 & 24.09 \\
314492 & 269.414533 & 65.349821 & 1.423 & \ha & 23.79 & $+1802$ & 9.18 & 3.59 \\
241614 & 269.456838 & 65.243927 & 1.414 & \ha & 21.89 & $+592$ & 10.83 & 113.27 \\
290902 & 269.296758 & 65.315594 & 1.413 & \OIII & 23.24 & $+461$ & 9.24 & 4.81 \\
238794 & 269.397751 & 65.240091 & 1.410 & \ha & 22.50 & $+88$ & 10.32 & 27.19 \\
236924 & 269.444760 & 65.237513 & 1.428 & \OIII & 22.19 & $+2314$ & 10.67 & 0.06 \\
269792 & 269.290080 & 65.285325 & 1.429 & \ha & 23.30 & $+2549$ & 9.27 & 6.74 \\
321670 & 269.419172 & 65.359982 & 1.412 & \ha & 22.94 & $+329$ & 9.81 & 9.14 \\
289278 & 269.287107 & 65.313300 & 1.427 & \OIII & 24.63 & $+2253$ & 8.48 & 1.48 \\
322355 & 269.469124 & 65.360995 & 1.415 & \ha & 23.31 & $+710$ & 9.32 & 8.37 \\
322411 & 269.468842 & 65.361053 & 1.415 & \ha & 22.53 & $+711$ & 9.96 & 8.61 \\
233885 & 269.418810 & 65.233136 & 1.408 & \ha & 23.27 & $-106$ & 8.88 & 6.50 \\
233833 & 269.418915 & 65.233062 & 1.404 & \ha & 22.98 & $-613$ & 9.34 & 9.76 \\
304135 & 269.303980 & 65.334897 & 1.412 & \ha & 22.66 & $+326$ & 9.36 & 10.62 \\
232768 & 269.442642 & 65.231592 & 1.410 & \ha & 21.25 & $+196$ & 11.73 & 112.81 \\
289965 & 269.277553 & 65.314255 & 1.419 & \OIII & 24.51 & $+1226$ & 8.92 & 1.52 \\
234082 & 269.389037 & 65.233412 & 1.409 & \ha & 21.85 & $+55$ & 10.22 & 35.43 \\
325565 & 269.438665 & 65.365553 & 1.412 & \ha & 21.03 & $+364$ & 10.60 & 47.28 \\
235698 & 269.367154 & 65.235729 & 1.402 & \OIII & 22.68 & $-922$ & 9.95 & 12.61 \\
232242 & 269.376048 & 65.230816 & 1.395 & \ha & 24.26 & $-1754$ & 8.94 & 2.38 \\
257306 & 269.272152 & 65.266743 & 1.423 & [\ion{N}{2}] & 23.73 & $+1785$ & 8.86 & 2.65 \\
301859$^{\dagger}$ & 269.273124 & 65.331624 & 1.413 & [\ion{N}{2}] & 21.25 & $+553$ & \nodata & \nodata \\
301303$^{\dagger}$ & 269.270596 & 65.330833 & 1.417 & \ha & 21.22 & $+994$ & \nodata & \nodata \\
299483 & 269.267161 & 65.328248 & 1.417 & \ha & 22.18 & $+1034$ & 9.88 & 53.50 \\
235748 & 269.319582 & 65.235787 & 1.408 & \ha & 23.10 & $-99$ & 10.17 & 12.76 \\
334929 & 269.434779 & 65.378669 & 1.431 & \ha & 22.81 & $+2687$ & 9.18 & 7.72 \\
294465 & 269.245763 & 65.320753 & 1.420 & \ha & 24.67 & $+1421$ & 9.11 & 1.14 \\
329266 & 269.527556 & 65.370737 & 1.401 & \ha & 21.64 & $-974$ & 10.11 & 37.66 \\
329426 & 269.527780 & 65.370946 & 1.409 & \ha & 23.53 & $+34$ & 8.90 & 4.86 \\
330918 & 269.518289 & 65.372980 & 1.432 & \OIII & 25.23 & $+2839$ & 8.51 & 0.94 \\
301950 & 269.252435 & 65.331749 & 1.418 & \ha & 21.01 & $+1148$ & 10.76 & 127.13 \\
221182 & 269.410358 & 65.214932 & 1.407 & \ha & 22.78 & $-215$ & 9.69 & 11.37 \\
221341 & 269.404892 & 65.215140 & 1.408 & \ha & 23.09 & $-173$ & 9.91 & 8.17 \\
233375 & 269.307942 & 65.232449 & 1.417 & \ha & 22.32 & $+967$ & 10.13 & 78.31 \\
336530 & 269.387494 & 65.380967 & 1.431 & \ha & 22.26 & $+2708$ & 9.66 & 14.44 \\
333539 & 269.516935 & 65.376715 & 1.386 & \ha & 23.32 & $-2819$ & 9.46 & 8.75 \\
301307 & 269.243157 & 65.330836 & 1.430 & \ha & 23.59 & $+2649$ & 9.81 & 6.13 \\
292948$^{\dagger}$ & 269.232513 & 65.318501 & 1.416 & \ha & 19.48 & $+869$ & \nodata & \nodata \\
220626 & 269.486982 & 65.214101 & 1.400 & \ha & 23.45 & $-1149$ & 8.86 & 4.34 \\
303302 & 269.242133 & 65.333731 & 1.419 & \OIII & 23.71 & $+1203$ & 8.63 & 2.89 \\
233701$^{\ddagger}$ & 269.292095 & 65.232901 & 1.408 & \ha & 21.91 & $-97$ & \nodata & \nodata \\
265226 & 269.224406 & 65.278657 & 1.426 & \OIII & 23.98 & $+2078$ & 8.96 & 2.75 \\
275267 & 269.217659 & 65.293422 & 1.433 & \ha & 22.36 & $+2958$ & 10.23 & 18.40 \\
231419 & 269.283192 & 65.229588 & 1.406 & \OIII & 24.29 & $-346$ & 9.38 & 2.18 \\
232580 & 269.278701 & 65.231295 & 1.409 & \ha & 21.68 & $+21$ & 10.65 & 20.54 \\
276630 & 269.210683 & 65.295307 & 1.419 & \ha & 22.97 & $+1316$ & 9.30 & 8.62 \\
230086 & 269.585010 & 65.227590 & 1.410 & \OIII & 24.50 & $+116$ & 8.54 & 1.04 \\
275920 & 269.202259 & 65.294327 & 1.412 & \ha & 23.48 & $+417$ & 8.96 & 5.70 \\
236334 & 269.254740 & 65.236653 & 1.412 & \ha & 22.55 & $+373$ & 9.83 & 15.18 \\
345486 & 269.379983 & 65.393758 & 1.421 & \ha & 24.01 & $+1536$ & 9.78 & 5.16 \\
243518 & 269.223467 & 65.246627 & 1.416 & \ha & 22.25 & $+826$ & 10.41 & 17.32 \\
221870 & 269.286008 & 65.215855 & 1.411 & \ha & 22.89 & $+267$ & 10.02 & 13.29 \\
218550 & 269.570848 & 65.211137 & 1.426 & \OIII & 25.33 & $+2174$ & 8.75 & 0.66 \\
208283 & 269.504456 & 65.196497 & 1.412 & \ha & 21.76 & $+326$ & 10.45 & 24.71 \\
245920 & 269.659653 & 65.250042 & 1.426 & [\ion{N}{2}] & 21.80 & $+2174$ & \nodata & \nodata \\
348214 & 269.550827 & 65.397597 & 1.410 & \ha & 23.21 & $+126$ & 9.43 & 6.46 \\
213243 & 269.584338 & 65.203582 & 1.410 & \OIII & 24.98 & $+119$ & 8.20 & 0.99 \\
355813 & 269.506996 & 65.408492 & 1.433 & \ha & 21.33 & $+2944$ & 9.76 & 31.34 \\
265282 & 269.707021 & 65.278737 & 1.429 & \ha & 22.64 & $+2503$ & 9.32 & 11.38 \\
227616 & 269.654663 & 65.224067 & 1.396 & \OIII & 22.40 & $-1618$ & 9.45 & 17.43 \\
261418 & 269.717542 & 65.272832 & 1.408 & \OIII & 22.73 & $-107$ & 9.58 & 8.19 \\
360152 & 269.353986 & 65.414794 & 1.429 & \OIII & 23.41 & $+2506$ & 9.03 & 4.87 \\
263005 & 269.149060 & 65.275282 & 1.423 & \ha & 23.40 & $+1750$ & 9.49 & 6.27 \\
193913 & 269.489554 & 65.174714 & 1.423 & \ha & 21.31 & $+1805$ & 10.81 & 19.77 \\
303792 & 269.138198 & 65.334463 & 1.425 & \ha & 21.88 & $+1955$ & 9.75 & 23.68 \\
194213 & 269.542497 & 65.175152 & 1.415 & \ha & 25.21 & $+781$ & 8.43 & 0.73 \\
227035 & 269.693652 & 65.223201 & 1.423 & \OIII & 25.00 & $+1800$ & 9.18 & 0.72
\enddata
\tablecomments{A dagger ($\dagger$) marks a spectroscopically confirmed AGN and a double dagger ($\ddagger$) marks an AGN candidate.
We calculate $\Delta v$ from unrounded redshifts relative to the core median, $z=1.4089195$.
We report posterior medians for the stellar mass and the SFR averaged over the past 100\,Myr, excluding F146 from the SED fits.
For these additional members, we include only IRAC measurements that pass the photometric quality screen. The core fits in Table~\ref{tab:members} use both IRAC bands for all 19 fitted galaxies.
We omit stellar masses and SFRs for the four confirmed AGN, the tentative broad-\ha\ source 233701, and two galaxies with fewer than five usable bands (713815 and 245920).}
\end{deluxetable*}

\bibliographystyle{aasjournalv7}
\bibliography{Roman_refs}
\end{document}